\documentclass[10pt,journal,final,twocolumn]{IEEEtran}
\IEEEoverridecommandlockouts

\usepackage{graphics}
\usepackage{graphicx}
\usepackage{subfigure}
\usepackage{epstopdf}
\usepackage{epsfig}
\usepackage[cmex10]{amsmath}
\usepackage{amssymb}
\usepackage{times}
\usepackage{ntheorem}
\usepackage{pifont}
\usepackage{stfloats}
\usepackage{bm}
\usepackage{color}
\usepackage{makecell}
\usepackage{array}
\usepackage{multirow}
\usepackage{booktabs}
\usepackage{algorithm}
\usepackage{algorithmicx}
\usepackage{algpseudocode}
\usepackage{diagbox}

\allowdisplaybreaks

\begin{document}

\title{Explainable Cross-Modal Foundation Model for ISAC Channel Estimation}

\author{ Peihao Dong,~\IEEEmembership{Member,~IEEE}, Renbin Li,	 Shen Gao,
	 and Qihui Wu,~\IEEEmembership{Fellow,~IEEE}
	\thanks{
		
		Peihao Dong, Renbin Li, and Qihui Wu are with the College of Electronic and Information Engineering, Nanjing University of Aeronautics	and Astronautics, Nanjing 211106, China (e-mail: phdong@nuaa.edu.cn; renbinli@nuaa.edu.cn; wuqihui2014@sina.com).
		
		Shen Gao is with the School of Communications and Information Engineering, Nanjing University of Posts and Telecommunications, Nanjing 210003, China, and also with the National Mobile Communications Research Laboratory, Southeast University, Nanjing 211111, China (e-mail: gaoshen@njupt.edu.cn).

		}%

}

\IEEEtitleabstractindextext{	
\begin{abstract}
In integrated sensing and communication systems, the information of targets that also act as scatterers can be utilized to improve the channel estimation accuracy. However, it is difficult to efficiently utilize the information due to the heterogeneity between communication and radar signals and the dependence on prior knowledge of overlapping information and target position information. In this article, a cross-modal channel estimation foundation model (CM-CEFM) is proposed to fuse the heterogeneous communication and radar signals. Via elaborating the preprocessing, embedding, and postprocessing modules, the large language model (LLM) module can be effectively incorporated into the backbone of CM-CEFM. Thus CM-CEFM can directly use the raw radar echo signal as the sensing modality input instead of relying on the prior information. The Shapley value is used to analyze the modality contributions of communication and radar sensing inputs, which helps disclose the enhancement mechanism of sensing-aided channel estimation. Then a gradient-based layer attribution method is developed to determine which layers of the LLM module are suitable to fine-tune, which provides the theoretical guidance for the sustainable design of CM-CEFM. With a tractable analytical approach, the Cramer-Rao lower bound of the sensing-aided channel estimation is derived to demonstrate whether the radar sensing information impacts the theoretical bound  and to act as a reference bound to evaluate the performance of CM-CEFM. Simulation results visualize and validate the explainability of CM-CEFM, after which the effectiveness of CM-CEFM is verified in terms of the performance superiority, effects of the key modules and training strategy, and robustness to mismatched scenarios.
\end{abstract}

}

\maketitle

\IEEEdisplaynontitleabstractindextext

%
\IEEEpeerreviewmaketitle
	
\section{Introduction}

Driven by the vision of sixth-generation (6G) wireless networks, future communication systems are expected to support not only ubiquitous high-rate data transmission but also high-precision perception of the surrounding environment. In this context, integrated sensing and communication (ISAC) has emerged as a promising paradigm by enabling communication and sensing functions to share spectral resources, hardware platforms, and signal processing procedures, and is thus widely regarded as one of the key technologies for 6G \cite{F. Liu}, \cite{J. Li}, \cite{Z. Wei}. Meanwhile, extremely large-scale multiple-input multiple-output (XL-MIMO) significantly improves spatial resolution and array gain by enlarging the antenna aperture, enabling ISAC systems to achieve stronger sensing capability and higher communication throughput \cite{Z. Wang}, \cite{H. Lu}. The integration of ISAC and XL-MIMO thus brings both new opportunities and the need for redesigned physical-layer models and signal processing methods. This trend has motivated extensive research on related topics, such as dual-functional radar-communication \cite{F. Liu_Waveform}, intelligent reflecting surface (IRS)-assisted sensing \cite{X. Hu}, \cite{Z. Yu}, joint waveform optimization \cite{R. Zhang} and unmanned aerial vehicle-assisted sensing networks \cite{R. Zhang_UAV}.

However, realizing these capabilities critically relies on accurate channel state information (CSI), making reliable channel estimation essential for ISAC systems. In \cite{M. Cui}, dictionary-based polar-domain simultaneous orthogonal matching pursuit (P-SOMP) methods were proposed, although they suffer from off-grid errors and high computational costs due to near-field spatial non-stationarity. In \cite{J. Cao}, sparse Bayesian learning (SBL) was developed to improve accuracy, but its iterative overhead hinders real-time deployment. In \cite{K. Xu}, projection-domain feature exploitation was introduced to enhance estimation performance. In \cite{L. Zhou}, distributed SBL and hybrid message passing were leveraged to further improve accuracy and target detection. Despite these efforts, traditional model-based methods still face the tradeoff problem between the estimation accuracy and computational efficiency in dynamic wireless environments, especially under the low signal-to-noise ratio (SNR) condition and large number of antennas.

To break through the inherent limitations of these model-based approaches, deep learning (DL)-based channel estimation has attracted increasingly more attention. Specifically, related works have mushroomed focusing on lightweight design \cite{S. Gao}, Transformer-based architectures \cite{S. Li}, generative modeling approaches including generative adversarial network (GAN) \cite{S. Luan} and score-based diffusion models \cite{M. Arvinte}, Brownian bridge-based denoising mechanisms \cite{S. Xu}, IRS-assisted channel estimation frameworks \cite{Y. Liu}, and so on. By learning the complicated channel characteristics from training data, these DL-based channel estimation methods possess at least one of advantages in terms of the performance, complexity, and robustness compared with traditional methods.

Beyond regular DL models, large language models (LLMs) \cite{GPT4} and foundation models (FMs) have been recently introduced to reshape the paradigm of wireless communications, leveraging their superior representation and generalization capabilities to address complex physical-layer tasks. Extensive investigations have demonstrated their effectiveness in various tasks, including channel prediction \cite{B. Liu}, \cite{H. Yang}, beam prediction \cite{Y. Sheng}, CSI feedback for massive MIMO systems \cite{J. Wu}, and joint sensing and communication optimization for ISAC systems \cite{Q. Cheng}. These advancements highlight the potential of LLM-driven frameworks as a transformative approach to manage the inherent complexity and cross-task requirements of future wireless systems.

Meanwhile, recent studies reveal that communication scatterers and sensing targets in ISAC systems may exhibit partial spatial overlap, suggesting that a joint treatment of sensing and communication information could be beneficial to both channel estimation and target sensing \cite{F. Liu_2020}, \cite{Z. Huang}. Therefore, various sensing-aided channel estimation strategies have been developed to harness such synergies. In \cite{C. Qing}, echo signals were utilized as the prior information to assist channel estimation in orthogonal frequency division multiplexing systems. Aiming at fusing heterogeneous features, a cross-attention transformer-based network was introduced in \cite{P. Dong_Sensing} for near-field ISAC systems. Additionally, joint SBL was proposed in \cite{K. Chen} to exploit the common sparsity, while sensing-aided joint parameter association and signal detection were realized for orthogonal time frequency space-based ISAC systems in \cite{X. Yang_TVT}. In \cite{S. Wang}, a sensing-assisted linear minimum mean square error (LMMSE) channel estimation scheme is proposed by considering the sensing error. Considering the consistent channel estimation and radar sensing tasks, a two-stage channel estimation scheme with the uplink-downlink cooperation was developed in \cite{X. Yang_WCL}. Through properly capturing the commonalities between sensing and communication signals, these approaches improve channel estimation accuracy.

Despite significant advances, the ISAC channel estimation still faces several critical challenges. First, the property of ISAC channels with overlapped scatterers and targets hasn't been fully exploited due to the difficulty of fusing heterogeneous communication and radar signals. The dependence on the prior knowledge of the overlapping information and target position information further hinders the sensing-aided channel estimation. Moreover, as the application is diversified and the performance requirements of ISAC systems keep growing, designing the channel estimation DNN becomes increasingly challenging. The widely used way is to design DNNs based on the experience and result feedback. The lack of theoretical guidance is prone to overwhelm the scalability and sustainability of the DNN design. Explainable AI has been recently applied to better understand DNNs and provide the methodology of DNN design for various wireless communication tasks including channel estimation \cite{A. K. Gizzini}, \cite{N. T. Nguyen}, beam prediction \cite{N. Khan}, adversarial defense for modulation recognition \cite{P. Dong_XAI}, and so on. Therefore, to address the challenges mentioned above, an explainable cross-modal channel estimation FM (CM-CEFM) is proposed for ISAC systems in this article. The main contributions of this paper are summarized as follows:

\begin{itemize}[\IEEEsetlabelwidth{Z}]
\item[1)] The proposed CM-CEFM realizes the sensing-enhanced channel estimation by addressing the problem of fusing the heterogeneous communication pilot modality and radar echo modality. CM-CEFM is composed of the multimodal preprocessing module, multimodal embedding module, LLM module, and postprocessing module. Via elaborating the other three modules, the LLM module can be effectively incorporated into the backbone of CM-CEFM to play the role of deeply grasping the heterogeneous features. By doing this, CM-CEFM can directly use the raw radar echo signal as the sensing modality input instead of relying on the pre-estimated position information of all targets as well as the prior knowledge indicating which scatterers and targets are overlapped. A training strategy for CM-CEFM using the synthetic dataset is also developed to deliver a unified model applicable to different scenarios.

\item[2)] The explainability of CM-CEFM is investigated to disclose the enhancement mechanism of sensing-aided channel estimation and to guarantee the sustainable design with the theoretical guidance. The Shapley value is used to formulate the analysis method of the modality contribution, which helps reveal the interactive relationship between the communication pilot modality and radar echo modality as well as their respective roles in the channel estimation. The modality contribution analysis is also useful to demonstrate the improved effect of the LLM module of CM-CEFM in utilizing the sensing information. Then a gradient-based layer attribution (GLA) method is developed to determine which layers of the LLM module are fine-tuned by jointly considering the inheritance representation contribution and individual representation contribution of the layer.

\item[3)] With a tractable analytical approach, the Cramer-Rao lower bound (CRLB) of the sensing-aided channel estimation is derived to demonstrate whether the radar sensing information impacts the theoretical bound of channel estimation and to act as a reference bound to evaluate the performance of CM-CEFM. Then extensive simulation results are presented to validate the effectiveness of the proposed CM-CEFM as well as to visualize the explainability of CM-CEFM. The enhancement mechanism of sensing-aided channel estimation using CM-CEFM is clearly demonstrated based on SHapley Additive exPlanations (SHAP) and the GLA-based LLM fine-tuning strategy is validated. CM-CEFM is comprehensively evaluated in terms of the performance superiority, effects of LLM module and training strategy, and robustness to mismatched scenarios.

\end{itemize}

The rest of this article is organized as follows. Section II describes the ISAC system model with overlapped scatterers and targets regarding to the channel estimation task, based on which Section III elaborates the proposed CM-CEFM with the detailed network architecture and training strategy. Section IV investigates the explainability of CM-CEFM to extract the theoretical guidance. Section V further derives the CRLB of sensing-aided channel estimation to provide the unbiased performance bound. Simulation results are shown in Section VI, followed by Section VII concluding this article.

\emph{Notations}: In this article, we use upper and lower case boldface letters to denote matrices and vectors, respectively. $(\cdot)^T$, $(\cdot)^{H}$, $\mathrm{tr}(\cdot)$, $\Re\{\cdot\}$, $\Im\{\cdot\}$ and $\mathbb{E}\{\cdot\}$ represent the transpose, conjugate transpose, trace, real part, imaginary part, and expectation, respectively. $\|\mathbf{a}\|$ denotes Euclidean norm of vector $\mathbf{a}$, $|\mathcal{A}|$ denotes the cardinality of set $\mathcal{A}$, and $\odot$ denotes the Hadamard product. $\mathcal{CN}(0,\sigma^2)$ represents a circular symmetric complex Gaussian (CSCG) distribution with variance $\sigma^2$.

\section{System Model}

\begin{figure}[t]
	\centering
	\includegraphics[width=0.45\textwidth]{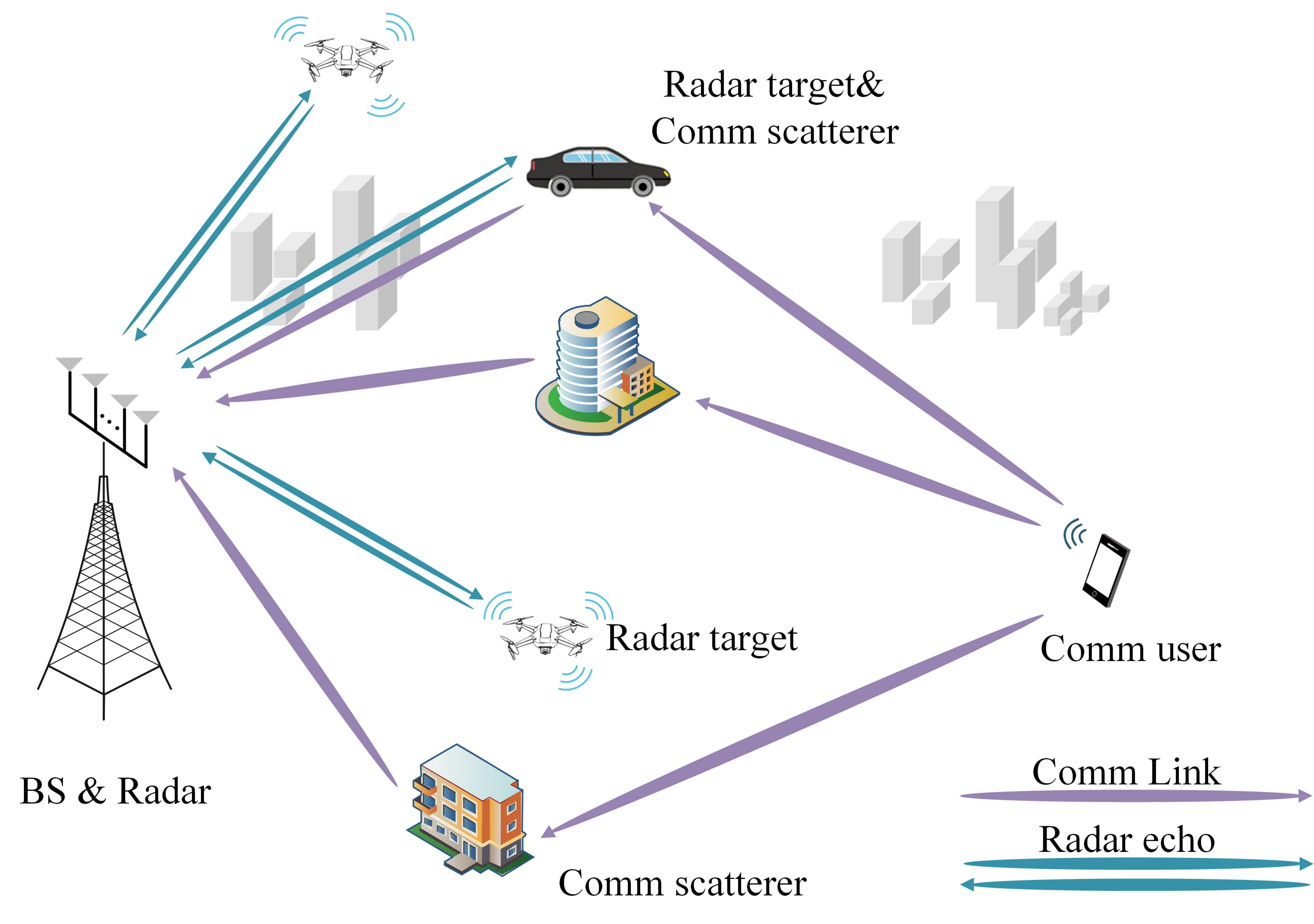}
	\caption{The ISAC system with overlapped scatterers and targets.}
	\label{Fig1}
\end{figure}

We study the uplink channel estimation for an ISAC system as shown in Fig.~\ref{Fig1}. A base station (BS) equipped with $M$ antennas communicates with a single-antenna user and meanwhile it operates as a monostatic radar to sense $K$ targets. Signals are transmitted between the BS and user via an $L$-path channel. Due to the consistency of the scattering characteristic, several, e.g., $X$, of $K$ targets may also act as the scatterers of the $L$-path channel, leading to a partial overlap between communication scatterers and radar targets with $0 \leq X \leq \min(K,L)$.

To estimate the uplink channel $\mathbf{h}_\mathrm{c}\in \mathbb{C}^{M \times 1}$ between the user and BS, the user sends the pilot signal $x_{\mathrm{c}}$ with the power $P_{\mathrm{c}}$ and the received signal at BS can be written as
\begin{equation}
	\label{eqn_yC}
	\mathbf{y}_{\mathrm{c}} = \sqrt{P_{\mathrm{c}}}\mathbf{h}_\mathrm{c} x_{\mathrm{c}} + \mathbf{n}_{\mathrm{c}},
\end{equation}
where $\mathbf{n}_{\mathrm{c}} \sim \mathcal{C} \mathcal{N} \left(0, \sigma_{\mathrm{c}}^2 \mathbf{I} \right)$ represents the additive white Gaussian noise (AWGN) with the variance $\sigma_{\mathrm{c}}^2$. The separation of near-field and far-field propagation effects is determined by the Rayleigh distance $D_{\mathrm{Ray}} = \frac{2 D_\mathrm{a}^2}{\lambda}$, where $D_\mathrm{a}$ represents the array aperture and ${\lambda}$ is the carrier wavelength. For an $M$-element uniform linear array (ULA) equipped with the adjacent antenna spacing of $d=\frac{\lambda}2$, the Rayleigh distance is given by $D_{\text{Ray}}= \frac{2 D_\mathrm{a}^2}{\lambda} = \frac{1}{2} M^2 \lambda$. That is, if the XL-MIMO array is applied at BS, the signal propagation is prone to experience the near-field effect and thus $\mathbf{h}_\mathrm{c}$ is expressed as
\begin{equation}
	\label{eqn_hC}
	\mathbf{h}_\mathrm{c} = \sqrt{\frac{M}{L}} \sum_{l=1}^{L} g_l \mathbf{a}(\phi_l, r_l),
\end{equation}
where $ g_l$ and $\mathbf{a}(\phi_l, r_l)$ respectively denote the path gain and the array response vector at the BS of the $l$-th path. Specifically, $\mathbf{a}(\phi_l, \!r_l)$ is given by
\begin{equation}
	\mathbf{a}(\phi_l, r_l) = \frac{1}{\sqrt{M}} [ e^{-j \frac{2\pi}{\lambda} (r_{l,1} - r_l)}, \ldots, e^{-j \frac{2\pi}{\lambda} (r_{l,M} - r_l)} ]^T,
\end{equation}
where $\phi_l \in \left[ -\frac{\pi}{2}, \frac{\pi}{2} \right]$ denotes the azimuth angle of arrival (AoA), $r_l$ and $ r_{l,m} = \sqrt{r_l^2 + \delta_m^2 d^2 - 2 r_l \delta_m d \sin \phi_l}$ represent the distances from the $l$-th scatterer to the center and from the $l$-th scatterer to the $m$th antenna of the BS array, respectively, with $\delta_m = \frac{2m - M - 1}{2}, m = 1, \ldots, M$.

Due to the partial overlap between communication scatterers and radar targets, the radar echo signal can provide the additional information to enhance the channel estimation. The BS carries out the radar sensing by transmitting the probing signal and then receiving the echo signal reflected by targets. The received echo signal is given by
\begin{equation}
	\label{eqn_yR}
	\mathbf{y}_{\mathrm{r}} = \sqrt{P_{\mathrm{r}}}\mathbf{H}_\mathrm{r} \mathbf{x}_{\mathrm{r}} + \mathbf{n}_{\mathrm{r}},
\end{equation}
where $\mathbf{H}_\mathrm{r} \in \mathbb{C}^{M \times M}$, $\mathbf{x}_{\mathrm{r}}\in \mathbb{C}^{M \times 1}$, and $\mathbf{n}_{\mathrm{r}} \sim \mathcal{C} \mathcal{N} \left( {0}, \sigma_{\mathrm{r}}^2 \mathbf{I} \right) \in \mathbb{C}^{M \times 1}$ denote the sensing channel matrix, the probing signal with the power $P_{\mathrm{r}}$ and the AWGN with the variance $\sigma_{\mathrm{r}}^2$, respectively. Specifically, the sensing channel matrix $\mathbf{H}_\mathrm{r}$ is expressed as
\begin{equation}
	\mathbf{H}_\mathrm{r} = \sum_{k=1}^{K} s_k \mathbf{a}(\theta_k, v_k) \mathbf{a}^\mathrm{H}(\theta_k, v_k),
\end{equation}
where $s_k$, $\theta_k\in\left[ -\frac{\pi}{2}, \frac{\pi}{2} \right]$, and $v_k$ respectively denote the reflection coefficient, the azimuth AoA at the BS and the distance to the center of the BS array corresponding to the $k$th target.

Although $\mathbf{y}_{\mathrm{r}}$ contains the additional information possible to improve the channel estimation accuracy, extracting the information and fusing with $\mathbf{y}_{\mathrm{c}}$ are still challenging due to the lack of prior knowledge and processing. In the following, we will focus on fusing $\mathbf{y}_{\mathrm{c}}$ and $\mathbf{y}_{\mathrm{r}}$ efficiently to enhance the channel estimation.

\section{Proposed CM-CEFM}

\begin{figure*}[t]
	\centering
	\includegraphics[width=0.9\textwidth]{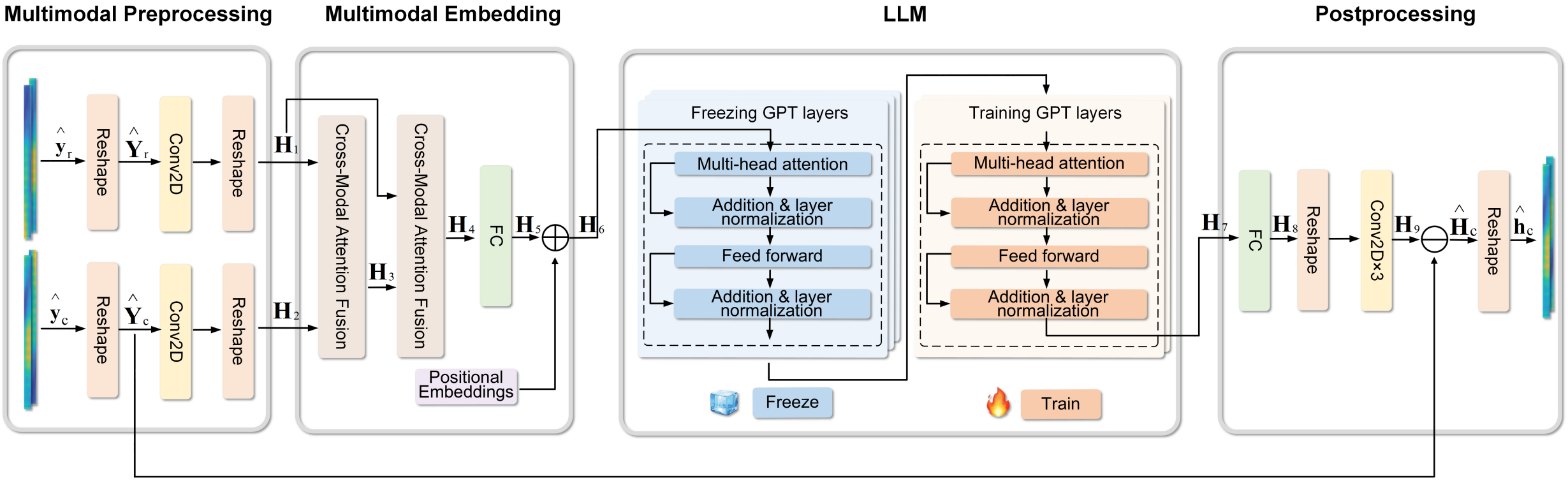}
	\caption{Network architecture of the proposed CM-CEFM.}
	\label{Fig2}
\end{figure*}

In this section, the proposed CM-CEFM is elaborated in terms of the network architecture and training strategy. In the network architecture, four modules constituting CM-CEFM are detailed sequentially. Then a hybrid training strategy is developed to guarantee the robustness of CM-CEFM in different scenarios.

\subsection{Network Architecture}

Although the radar sensing information is useful to improve the channel estimation accuracy, fusing it with the received pilot signal still poses two main challenges:  1) The accurate position information of targets can't be acquired with the simple or unreliable target searching. 2) The overlapping information indicating which targets also act as scatterers can't be acquired. To address the two challenges, CM-CEFM is elaborated to fuse $\mathbf{y}_{\mathrm{c}}$ and $\mathbf{y}_{\mathrm{r}}$ efficiently via four modules, i.e., multimodal preprocessing, multimodal embedding, LLM, and postprocessing modules, as shown in Fig.~\ref{Fig2}. By doing this, CM-CEFM is able to directly fuse the heterogeneous pilot and echo signals without need of acquiring the target position information and overlapping information mentioned above. In the following, the four modules are detailed sequentially.

\subsubsection{Multimodal Preprocessing Module}

This module is used to preprocess the multimodal received signals $\mathbf{y}_{\mathrm{c}}$ and $\mathbf{y}_{\mathrm{r}}$, in order to facilitate the following fusion procedure. Before inputting into CM-CEFM, $\mathbf{y}_{\mathrm{c}}$ and $\mathbf{y}_{\mathrm{r}}$ are scaled to weaken the noise therein. That is\footnote{For the proposed CM-CEFM, it requires the radar echo signal of only one time slot to assist the communication channel estimation. With the given $\mathbf{x}_{\mathrm{r}}$, $\mathbf{H}_{\mathrm{r}}\mathbf{x}_{\mathrm{r}}$ can be treated as a known and fixed operation on $\mathbf{H}_{\mathrm{r}}$, and thus it is necessary to remove $\mathbf{x}_{\mathrm{r}}$ from $\mathbf{y}_{\mathrm{r}}$.},
\begin{equation}
	\label{eqn_hatyC}
	\hat{\mathbf{y}}_{\mathrm{c}} = \frac{\mathbf{y}_{\mathrm{c}}}{\sqrt{P_{\mathrm{c}}}x_{\mathrm{c}}} = \mathbf{h}_\mathrm{c}  + \frac{\mathbf{n}_{\mathrm{c}}}{\sqrt{P_{\mathrm{c}}}x_{\mathrm{c}}},
\end{equation}
\begin{equation}
	\label{eqn_hatyR}
	\hat{\mathbf{y}}_{\mathrm{r}} = \frac{\mathbf{y}_{\mathrm{r}}}{\sqrt{P_{\mathrm{r}}}} = \mathbf{H}_\mathrm{r} \mathbf{x}_{\mathrm{r}} + \frac{\mathbf{n}_{\mathrm{r}}}{\sqrt{P_{\mathrm{r}}}}.
\end{equation}
Via splitting the real and imaginary parts and reshaping, $\hat{\mathbf{y}}_{\mathrm{r}}$ and $\hat{\mathbf{y}}_{\mathrm{c}}$ are transformed into two real-valued tensors, $\hat{\mathbf{Y}}_{\mathrm{r}} \in \mathbb{R}^{\sqrt{M} \times \sqrt{M} \times 2}$ and $\hat{\mathbf{Y}}_{\mathrm{c}} \in \mathbb{R}^{\sqrt{M} \times \sqrt{M} \times 2}$. Then $\hat{\mathbf{Y}}_{\mathrm{r}}$ and $\hat{\mathbf{Y}}_{\mathrm{c}}$ are respectively filtered by two convolutional layers with $F$ kernels and generated the corresponding $\sqrt{M} \times \sqrt{M} \times F$ feature maps. By flattening the feature maps over the first two dimensions, they are reshaped into the radar-modal feature $\mathbf{H}_{1} \in \mathbb{R}^{M \times F}$ and communication-modal feature $\mathbf{H}_{2} \in \mathbb{R}^{M \times F}$, respectively.

\subsubsection{Multimodal Embedding Module}

\begin{figure}[t]
	\centering
	\includegraphics[width=0.45\textwidth]{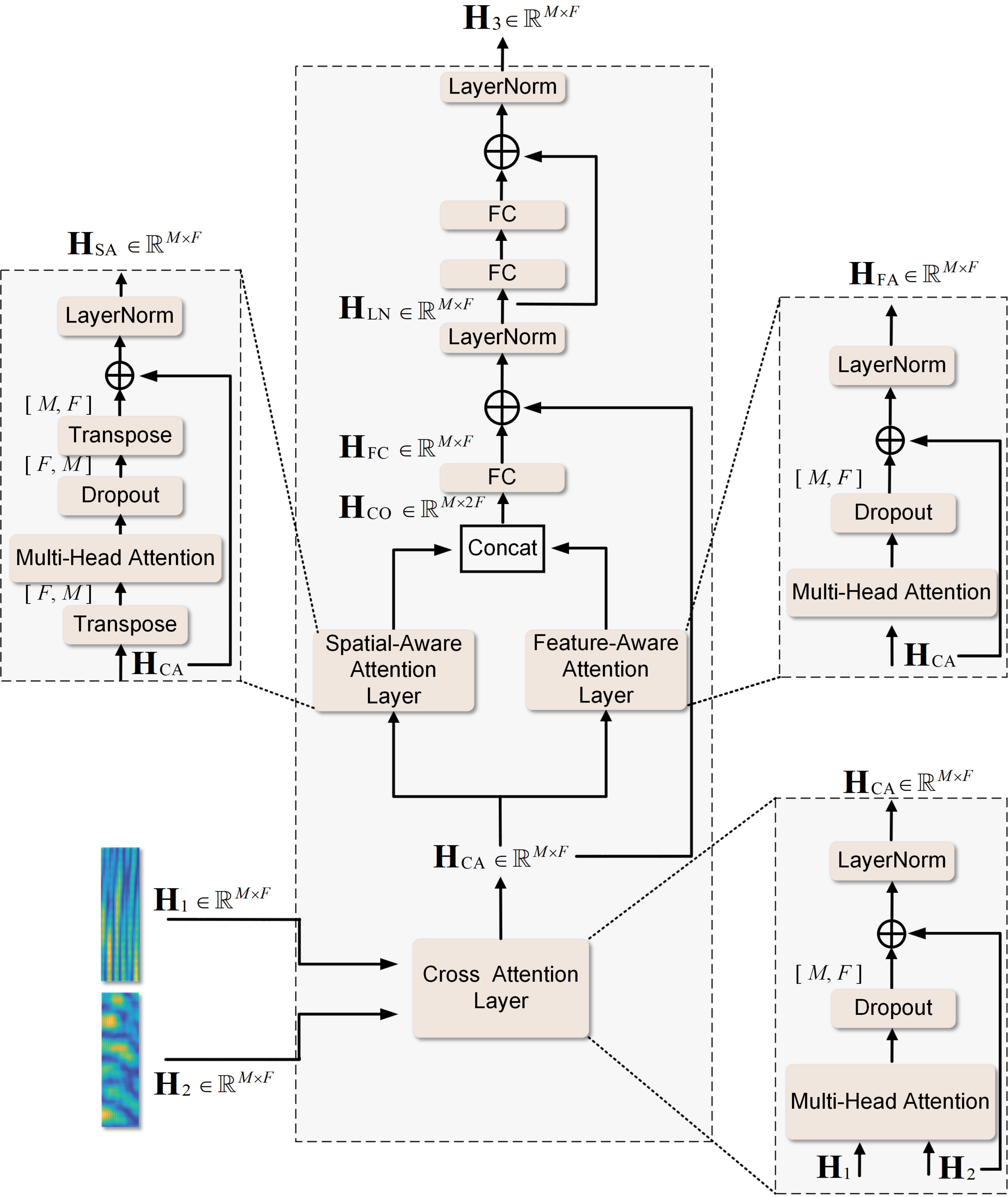}
	\caption{Illustration of cross-modal attention fusion block.}
	\label{Fig3}
\end{figure}

This module is used to fuse the radar-modal and communication-modal features and generate the tractable embedding feature for the subsequent LLM module. It consists of two cross-modal attention fusion (CMAF) blocks, one fully connected (FC) layer, and one positional encoding layer. As illustrated in Fig.~\ref{Fig3}, the operation of the first CMAF block is detailed as follows.

The multimodal features $\mathbf{H}_{1}$ and $\mathbf{H}_{2}$ are first processed by a cross-attention (CA) layer and generated the feature map $\mathbf{H}_{\text{CA}} \in \mathbb{R}^{M \times F}$. Then $\mathbf{H}_{\text{CA}}$ is respectively processed by a spatial-aware attention (SA) layer and a feature-aware attention (FA) layer, yielding two feature maps $\mathbf{H}_{\text{SA}} \in \mathbb{R}^{M \times F}$ $\mathbf{H}_{\text{FA}} \in \mathbb{R}^{M \times F}$. By concatenating $\mathbf{H}_{\text{SA}}$ $\mathbf{H}_{\text{FA}}$, the feature map $\mathbf{H}_{\text{CO}} \in \mathbb{R}^{M \times 2F}$ is obtained. In the following, a FC layer with the weight matrix $\mathbf{W}_{\mathrm{FC1}} \in \mathbb{R}^{2F \times F}$ is used to transform $\mathbf{H}_{\text{CO}}$ into $\mathbf{H}_{\text{FC}} \in \mathbb{R}^{M \times F}$ as
\begin{equation}
	\label{eqn_FC1}
	\mathbf{H}_{\text{FC}}=\mathbf{H}_{\text{CO}} \mathbf{W}_{\mathrm{FC1}}.
\end{equation}
By adding $\mathbf{H}_{\text{FC}}$ and $\mathbf{H}_{\text{CA}}$ and using layer normalization (LN), $\mathbf{H}_{\text{LN}} \in \mathbb{R}^{M \times F}$ is obtained. Two FC layers with the weight matrices $\mathbf{W}_{\mathrm{FC2}} \in \mathbb{R}^{F \times 2F}$ and $\mathbf{W}_{\mathrm{FC2}} \in \mathbb{R}^{2F \times F}$ are applied on $\mathbf{H}_{\text{LN}}$ sequentially to generate a feature map with the same size as $\mathbf{H}_{\text{LN}}$, which is then added with $\mathbf{H}_{\text{LN}}$. Via the final LN, the output feature map $\mathbf{H}_{3} \in \mathbb{R}^{M \times F}$ can be obtained.

The second CMAF block repeats the mentioned-above operations by treating $\mathbf{H}_{1}$ and $\mathbf{H}_{3}$ as the inputs and outputs the feature map $\mathbf{H}_{4} \in \mathbb{R}^{M \times F}$. To align with the input requirement of the subsequent LLM module, a FC layer is used to transform $\mathbf{H}_{4}$ into $\mathbf{H}_{5} \in \mathbb{R}^{M \times d_{0}}$, where $d_{0}$ denotes the LLM embedding dimension. After adding $\mathbf{H}_{5}$ with the positional embeddings to incorporate the spatial order, the output feature map $\mathbf{H}_{6} \in \mathbb{R}^{M \times d_{0}}$ is obtained.

In the following, the operations of CA layer with $h$ heads are detailed. The core of cross attention is using the radar-modal feature $\mathbf{H}_{1}$ to generate the query matrices while using the communication-modal feature $\mathbf{H}_{2}$ to generate the key and value matrices. For the $i$th head, the input features $\mathbf{H}_1$ and $\mathbf{H}_2$ are projected as
\begin{equation}
	\mathbf{Q}_i = \mathbf{H}_1\mathbf{W}_i^\mathrm{Q}, \quad \mathbf{K}_i = \mathbf{H}_2\mathbf{W}_i^\mathrm{K}, \quad \mathbf{V}_i = \mathbf{H}_2\mathbf{W}_i^\mathrm{V},
\end{equation}
where $\mathbf{W}_i^\mathrm{Q}, \mathbf{W}_i^\mathrm{K}, \mathbf{W}_i^\mathrm{V} \in \mathbb{R}^{F \times F}$ denote the corresponding weight matrices. Then the correlation matrix between the two modalities is given by
\begin{equation}
	\mathbf{E}_i = \text{Softmax}\left( \frac{\mathbf{Q}_i \mathbf{K}_i^T}{\sqrt{F}} \right),
\end{equation}
which is used to capture the shared structural features contained in both the communication and radar sensing information. Then the output of the $i$th head is given by
\begin{equation}
	\mathbf{Z}_i =\mathbf{ E}_{ i}\mathbf{ V}_i.
\end{equation}
After concatenating the outputs of all heads, a linear transformation is conducted as
\begin{equation}
	\mathbf{ Z} =  \text{Concat}(\mathbf{ Z}_1, \mathbf{ Z}_2, \dots, \mathbf{ Z}_h) \mathbf{W}^\mathrm{O},	
\end{equation}
where $\mathbf{W}^\mathrm{O}\in \mathbb{R}^{hF \times F}$ denotes the weight matrix. After dropout, the fused feature $\mathbf{Z}$ is then added with the initial communication-modal feature $\mathbf{H}_{2}$ to obtain the output of the CA layer, $\mathbf{H}_{\text{CA}}$. This shortcut addition operation improves the training stability and mitigates the gradient explosion.

The FA layer follows the same operations as the CA layer except for using the single input feature $\mathbf{H}_{\text{CA}}$ to generate the query, key, and value matrices. Compared with the FA layer, the SA layer uses $\mathbf{H}_{\text{CA}}^{T}$ as the input. It also inserts a transpose operation before the shortcut addition to keep the dimension consistence of its output $\mathbf{H}_{\text{SA}}$. It is noted that the input $\mathbf{H}_{\text{CA}}^{T}$ align with the dimension of the number of antennas $M$, which allows the SA layer to capture correlations across antenna elements and thus improves the estimation robustness.

\subsubsection{LLM Module}
Recent studies show that LLMs pretrained on large text corpora can be fine-tuned for wireless communication tasks like channel prediction and CSI feedback for massive MIMO systems \cite{B. Liu}, \cite{J. Wu}, which inspires us to incorporate the LLM module into CM-CEFM. The previous multimodal preprocessing and multimodal embedding modules act the role of transforming the wireless signals to the feature that can be grasped by the LLM, just like the embedding mechanism of input tokens in the regular LLM operation. The embedded feature $\mathbf{H}_6$ is fed into the LLM module and the output feature is $\mathbf{H}_{7} \in \mathbb{R}^{M \times d_{0}}$.

Specifically, GPT-2 is adopted as the backbone architecture of the LLM. The backbone of GPT-2 consists of a learnable positional embedding layer and a stack of Transformer decoder layers, where the number of layers and the feature dimensions can be flexibly adjusted based on specific requirements. The LLM module used in CM-CEFM consists of $N_{\mathrm{L}}$ Transformer decoder layers. To guarantee the training efficiency, the LLM module is only partially updated during the training of CM-CEFM. Specifically, $N_{\mathrm{L}}-N_{\mathrm{FT}}$ layers are frozen while the other $N_{\mathrm{FT}}$ layers are fine-tuned. In addition, the final LN layer in LLM module and the positional embeddings in multimodal embedding module are also fine-tuned. By doing this, CM-CEFM can leverage the general feature representations as well as effectively learn the task-specific channel characteristics. It is noting that the GPT-2 backbone in this framework can be readily replaced with other LLMs, with the consideration of balancing the training cost and performance requirement.
	
\subsubsection{Postprocessing Module}

This module starts with an FC layer, which transforms $\mathbf{H}_{7}$ to the feature map $\mathbf{H}_{8} \in \mathbb{R}^{M \times F}$. Then $\mathbf{H}_{8}$ is reshaped into a $\sqrt{M} \times \sqrt{M} \times F$ feature tensor to facilitate the subsequent dimension restoration. Then this feature tensor is processed by a refinement block consisting of three sequential convolutional layers. Each of the first two layers employs $64$ filters each to stabilize the feature extraction, while the third layer uses $2$ filters to deliver the extracted noise component $\mathbf{H}_9 \in \mathbb{R}^{\sqrt{M} \times \sqrt{M} \times 2}$. Then via a shortcut connection from the multimodal preprocessing module, $\mathbf{H}_9$ is subtracted from the noisy pilot matrix as
\begin{equation}
	\hat{\mathbf{H}}_{\mathrm{c}} = \hat{\mathbf{Y}}_{\mathrm{c}} - \mathbf{H}_9.
\end{equation}
Finally, the estimated complex-valued channel vector is given by
\begin{equation}
	\hat{\mathbf{h}}_{\mathrm{c}} = \mathcal{F}\left( [\hat{\mathbf{H}}_{\mathrm{c}}]_{:,:,1} + j [\hat{\mathbf{H}}_{\mathrm{c}}]_{:,:,2} \right),
\end{equation}
where $\mathcal{F}(\cdot)$ denotes the flatten operation.

\subsection{Training Strategy}

\begin{figure}[t]
	\centering
	\includegraphics[width=0.45\textwidth]{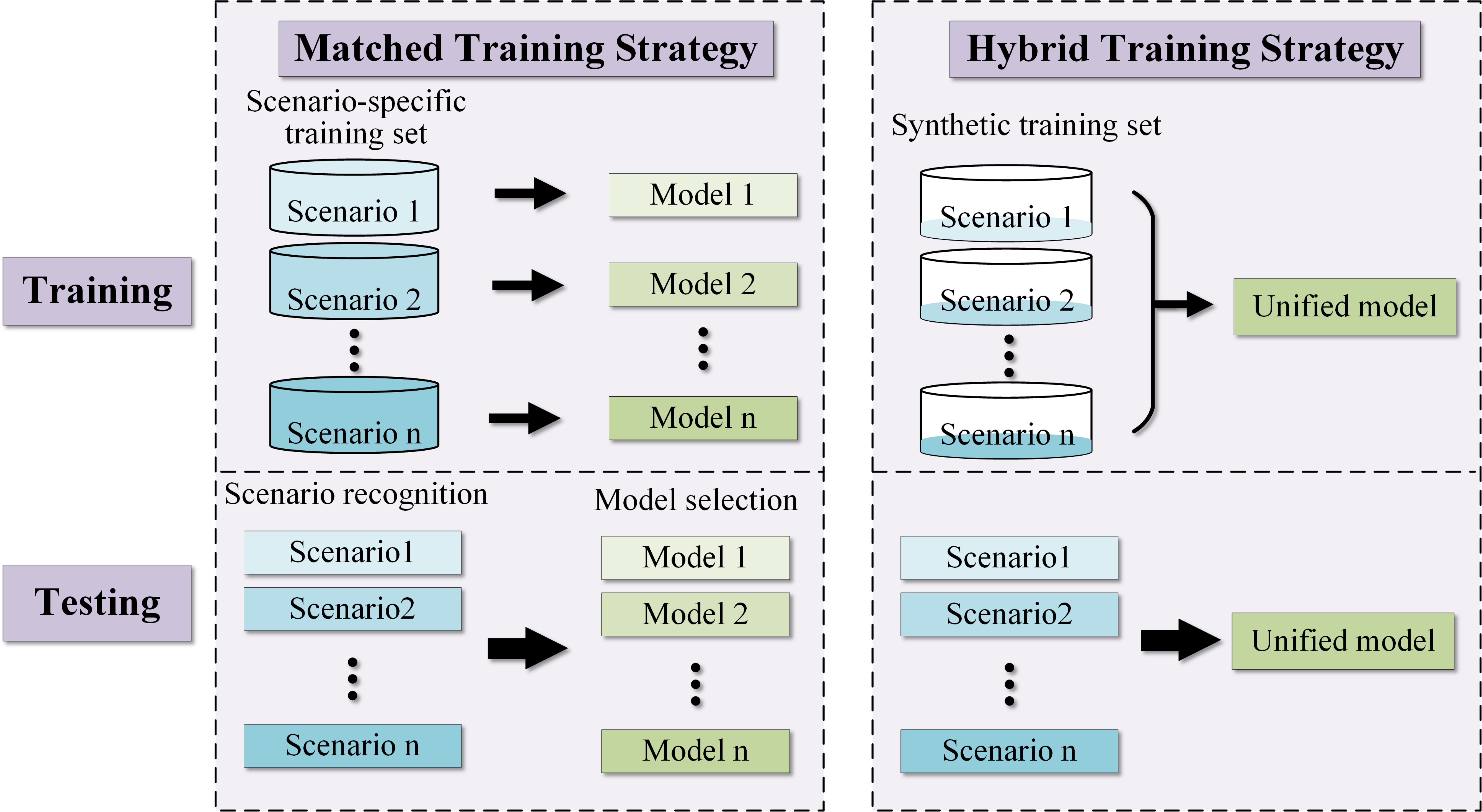}
	\caption{Matched training strategy and the proposed hybrid training strategy.}
	\label{Fig4}
\end{figure}

In this subsection, the training strategy of CM-CEFM is elaborated.

Generally, the trained CM-CEFM will be used to estimate channels at various scenarios with different SNR levels and different numbers of overlapped scatterers. A simple way is to train separate models for each of these scenarios. However, this will bring two main problems: 1) It will consume the extremely high computation resource for the offline training as well as the large memory space to store these models. 2) It needs the accurate scenario recognition and then selects the matched model, in order to avoid degrading the estimation performance.

To address the problems, a hybrid training strategy is developed. Specifically, the training strategy uses a synthetic training set to train a unified model. The training set covers various scenarios while the data volume of each scenario is reduced by $5\times$. The workflow comparison between the matched training strategy and the proposed hybrid training strategy is illustrated in Fig.~\ref{Fig4}. From the following simulation results, the hybrid training strategy achieves almost the better performance in different scenarios compared with the matched training strategy.

Based on the synthetic training set, the unified CM-CEFM is trained to minimize the mean squared error (MSE) loss as
\begin{equation}
	\mathcal{L} = \frac{1}{N_{\mathrm{tr}}} \sum_{j=1}^{N_{\mathrm{tr}}} \left\| {{\mathbf{h}}}^{(j)}_\mathrm{c} - \hat{\mathbf{h}}^{(j)}_\mathrm{c} \right\|^2,
\end{equation}
where $N_{\text{tr}}$ denotes the number of training samples, and the superscript ($j$) indicates the $j$-th sample.

\subsection{Complexity Analysis}

In this subsection, the computational complexity of the proposed CM-CEFM is analyzed module by module in terms of the number of floating-point operations (FLOPs).

\subsubsection{Multimodal Preprocessing Module}

The radar- and communication-modal inputs are first processed by convolutional layers. The corresponding computational complexity is given by
\begin{equation}
	\mathcal{C}_{\mathrm{MP}} \sim \mathcal{O}\left(4MG^2F\right),
\end{equation}
where $G$ denotes the side length of the convolutional kernel, while $M$ and $F$ denote the numbers of BS antennas and output feature maps, respectively.

\subsubsection{Multimodal Embedding Module}
The multimodal embedding module consists of two CMAF blocks and an FC projection layer, yielding the computational complexity of
\begin{equation}
	\begin{aligned}
		\mathcal{C}_{\mathrm{ME}} \sim \mathcal{O}\left(2\left(2hMF(5F+4M)+6MF^2\right)\ +MFd_{0}\right),
	\end{aligned}
\end{equation}
where $h$ and $d_{0}$ denote the number of attention heads and the LLM embedding dimension, respectively.

\subsubsection{LLM Module}
For the GPT-2 backbone consisting of $N_{\mathrm{L}}$ Transformer decoder layers, the main computational cost arises from the multi-head self-attention and feed-forward networks. Thus, its computational complexity is given by
\begin{equation}
	\mathcal{C}_{\mathrm{LLM}} \sim \mathcal{O}\left(N_{\mathrm{L}}\left(12Md_{0}^2+2M^2d_{0}\right)\right),
\end{equation}
where $N_{\mathrm{L}}$ denotes the number of Transformer decoder layers.

\subsubsection{Postprocessing Module}
The postprocessing module consists of an FC projection layer and three convolutional reconstruction layers. Its computational complexity can be expressed as
\begin{equation}
	\mathcal{C}_{\mathrm{P}} \sim \mathcal{O}\left(MFd_{0}+2MG^2F^2+2MG^2F\right).
\end{equation}

Therefore, the overall computational complexity of the proposed CM-CEFM is given by
\begin{equation}
	\mathcal{C}_{\mathrm{CM\text{-}CEFM}}=\mathcal{C}_{\mathrm{MP}}+\mathcal{C}_{\mathrm{ME}}+\mathcal{C}_{\mathrm{LLM}}+\mathcal{C}_{\mathrm{P}}.
\end{equation}

\section{Explainability of CM-CEFM}

As the performance requirements of various wireless communication tasks keep growing, designing the enabling DNNs becomes increasingly challenging. The widely used way is to design DNNs based on the experience and result feedback. The lack of theoretical direction hinders the scalability and sustainability of the DNN design. Therefore, the explainability of the proposed CM-CEFM is analyzed in this section. First, the Shapley value is introduced to analyze the modality contribution, which helps validate the enhancement mechanism of sensing-aided channel estimation. Then a GLA-based fine-tuning strategy is proposed to theoretically direct the fine-tuning of the LLM module in CM-CEFM.

\subsection{Shapley Value Based Modality Contribution Analysis}

Intuitively, the radar echo signal can be used to improve the channel estimation accuracy since it contains the position information of those overlapped scatterers. However, the mechanism of how the sensing information helps enhance the channel estimation is still unclear. To address this problem, the Shapley value is introduced to quantify the contributions of the communication-modality input and the radar-modality input. To facilitate the derivation of the Shapley value in this subsection, we tentatively rewrite the forms communication input, radar input, and output of CM-CEFM as $\bar{\mathbf{y}}_{\mathrm{c}}=[\hat{\mathbf{y}}_{\mathrm{c}}^{\text{Re}};\hat{\mathbf{y}}_{\mathrm{c}}^{\text{Im}}]$,  $\bar{\mathbf{y}}_{\mathrm{r}}=[\hat{\mathbf{y}}_{\mathrm{r}}^{\text{Re}};\hat{\mathbf{y}}_{\mathrm{r}}^{\text{Im}}]$, and $\bar{\mathbf{h}}_{\mathrm{c}}=[\hat{\mathbf{h}}_{\mathrm{c}}^{\text{Re}};\hat{\mathbf{h}}_{\mathrm{c}}^{\text{Im}}]$, respectively, where the superscript ``Re/Im" denotes the real or imaginary part. Then the contributions of the communication-modality input and radar-modality input are respectively given by
\begin{eqnarray}
\label{eqn_shapley_comm}
\varPhi_{\mathrm{c}} = \frac{1}{2M^2}\left(\sum_{i=1}^{M}\sum_{j=1}^{M} |\varphi_{i,j}^{\mathrm{c}}|+\sum_{i=M+1}^{2M}\sum_{j=M+1}^{2M} |\varphi_{i,j}^{\mathrm{c}}|\right),
\end{eqnarray}
\begin{eqnarray}
\label{eqn_shapley_radar}
\varPhi_{\mathrm{r}} = \frac{1}{2M^2}\left(\sum_{i=1}^{M}\sum_{j=1}^{M} |\varphi_{i,j}^{\mathrm{r}}|+\sum_{i=M+1}^{2M}\sum_{j=M+1}^{2M} |\varphi_{i,j}^{\mathrm{r}}|\right),
\end{eqnarray}
where $\varphi_{i,j}^{\mathrm{c}}$ denotes the Shapley value of the $i$th element in $\bar{\mathbf{h}}_{\mathrm{c}}$ versus the $j$th element in $\bar{\mathbf{y}}_{\mathrm{c}}$ and $\varphi_{i,j}^{\mathrm{r}}$ denotes the Shapley value of the $i$th element in $\bar{\mathbf{h}}_{\mathrm{c}}$ versus the $j$th element in $\bar{\mathbf{y}}_{\mathrm{r}}$. The calculations of $\varphi_{i,j}^{\mathrm{c}}$ and $\varphi_{i,j}^{\mathrm{r}}$ are analogous and we take $\varphi_{i,j}^{\mathrm{c}}$ as an example. Specifically, $\varphi_{i,j}^{\mathrm{c}}$ is expressed as \cite{S. Lundberg}
\setlength{\arraycolsep}{0.1em}
\begin{eqnarray}
\label{eqn_shapley_comm_singl}
\varphi_{i,j}^{\mathrm{c}} &&= \sum_{\mathcal{S} \subseteq \mathcal{F} \setminus \{j\}} \frac{|\mathcal{S}|!(|\mathcal{F}|\! -\! |\mathcal{S}| \!-\! 1)!}{|\mathcal{F}|!} \nonumber\\
&&\quad \times\left[ f(\mathbf{y}_{\mathcal{S} \cup \{j\}}, \mathbf{y}_{0}, \bar{\mathbf{y}}_{\mathrm{r}}) - f(\mathbf{y}_{\mathcal{S}}, \mathbf{y}_{0}, \bar{\mathbf{y}}_{\mathrm{r}}) \right],
\end{eqnarray}
where $\mathcal{F}$ and $\mathcal{S}$ denote the index set including all $M$ elements and an arbitrary subset, respectively, $\mathbf{y}_{\mathcal{A}}$ represents the input vector with elements indexed by set $\mathcal{A}$, and $f(\cdot)$ denotes the mapping function of CM-CEFM. Furthermore, we have $\mathbf{y}=\hat{\mathbf{y}}_{\mathrm{c}}^{\text{Re}}$ and $\mathbf{y}_{0}=\hat{\mathbf{y}}_{\mathrm{c}}^{\text{Im}}$ for $j=1,\ldots,M$ and $\mathbf{y}=\hat{\mathbf{y}}_{\mathrm{c}}^{\text{Im}}$ and $\mathbf{y}_{0}=\hat{\mathbf{y}}_{\mathrm{c}}^{\text{Re}}$ for $j=M+1,\ldots,2M$. However, it is challenging to calculate $\varphi_{i,j}^{\mathrm{c}}$ as (\ref{eqn_shapley_comm_singl}) since it needs to train the huge number of models for all possible $\mathcal{S}$. Then the integrated gradient is applied to approximate $\varphi_{i,j}^{\mathrm{c}}$ as
\setlength{\arraycolsep}{0.1em}
\begin{eqnarray}
\varphi_{i,j}^{\mathrm{c}} \approx (y_{j} - y_{j}') \int_0^1 \frac{\partial f(\mathbf{y}' + \alpha (\mathbf{y} - \mathbf{y}'),\mathbf{y}_{0}, \bar{\mathbf{y}}_{\mathrm{r}})}{\partial y_{j}} d\alpha,
\end{eqnarray}
where $\mathbf{y}$ and $\mathbf{y}'$ denote the original and reference input vectors, respectively, with $y_{j}$ and $y_{j}'$ corresponding to the $j$th elements. The scalar $\alpha$ ranging from $0$ to $1$ accounts for the smooth change of the input from $\mathbf{y}'$ to $\mathbf{y}$. The integrated gradient depends on the single the reference input vectors and thus may lead to the approximation bias. Then the integrated gradient is replaced by the expected gradient via sampling multiple reference input vectors in the distribution $\mathcal{D}$ and $\varphi_{i,j}^{\mathrm{c}}$ is finally approximated as
\setlength{\arraycolsep}{0.1em}
\begin{eqnarray}
\label{EG}
\varphi_{i,j}^{\mathrm{c}} \!\approx\!\! \underset{\mathbf{y}'\sim \mathcal{D}, \atop \alpha\sim \mathcal{U}(0,1)}{\mathbb{E}} \left[(y_{j} - y_{j}') \frac{\partial f(\mathbf{y}' + \alpha (\mathbf{y} - \mathbf{y}'),\mathbf{y}_{0}, \bar{\mathbf{y}}_{\mathrm{r}})}{\partial y_{j}} \right],
\end{eqnarray}
where $\mathcal{U}(0,1)$ denotes the uniform distribution from $0$ to $1$. Following (\ref{EG}), $\varphi_{i,j}^{\mathrm{r}}$ can be calculated by drawing $\mathbf{y}$ and $\mathbf{y}_{0}$ from $\bar{\mathbf{y}}_{\mathrm{r}}$ while replacing $\bar{\mathbf{y}}_{\mathrm{r}}$ with $\bar{\mathbf{y}}_{\mathrm{c}}$. So far, the contributions of the communication-modality input and the radar-modality input can be quantified.

\emph{Remark 1:} Although the improved estimation performance can also demonstrate the auxiliary effect of the radar sensing information, it is a comprehensive result affected by many factors. In contrast, the modality contribution analysis focuses on quantifying the impacts of the model inputs, which helps reveal the interactive relationship between the communication pilot modality and radar echo modality as well as their respective roles in the channel estimation. Therefore, the modality contribution analysis is suitable to reveal the enhancement mechanism of sensing-aided channel estimation.

\subsection{GLA-Based Fine-tuning Strategy}

Though the LLM module plays an important role in the overall estimation task, it is inefficient to train all Transformer layers therein due to the huge amount of parameters. Therefore, we investigate which layers of the LLM module are fine-tuned as per their contributions. To quantify the layer contributions to the final estimated channel, GLA is used to analyze the importance of intermediate layer features of the LLM module, which is built upon the principle of axiomatic attribution and gradient-based interpretability \cite{Sundararajan, Ancona}. Specifically, the layer contribution includes the importance of the layer output and the importance of the feature transformation introduced by the layer. By drawing on recent advancements in gradient-based attribution for uncertainty analysis and signal reconstruction networks \cite{H. Wang, A. Yu}, GLA provides a robust metric to identify the most task-relevant layers, thereby enabling the efficient fine-tuning for the LLM module.

With the estimated channel $\mathbf{h}^{(j)}_\mathrm{c}$ and the label $\hat{\mathbf{h}}^{(j)}_\mathrm{c}$, the GLA objective function for the feature attribution is defined as the negative sum of the normalized MSE (NMSE) over a batch of size $N_{\text{ba}}$, i.e.,
\begin{equation}
	\mathcal{L}_{\mathrm{G}} = -\sum_{j=1}^{N_{\text{ba}}}\frac{\| {{\mathbf{h}}}^{(j)}_\mathrm{c} - \hat{\mathbf{h}}^{(j)}_\mathrm{c} \|^2}{\| \mathbf{h}^{(j)}_\mathrm{c} \|^2},
\end{equation}
where the superscript ($j$) denotes the $j$-th sample.

For an intermediate feature tensor $\mathbf{Z}$, its importance matrix with respect to $\mathcal{L}_{\mathrm{G}}$ is defined as
\begin{equation}
	\mathbf{R} = \mathbf{Z}\odot\frac{\partial \mathcal{L}_{\mathrm{G}}}{\partial \mathbf{Z}},
\end{equation}
Let $\mathbf{Z}^{(l)}_{\mathrm{in}}$ and $\mathbf{Z}^{(l)}_{\mathrm{out}}$ denote the input feature and output feature of the $l$th layer, respectively. Then the importance of the layer output is defined as
\begin{equation}
	\bar{r}^{(l)}_{\mathrm{out}}=\frac{1}{C^{(l)} P^{(l)}}\sum_{c=1}^{C^{(l)}}\sum_{p=1}^{P^{(l)}}\left|[\mathbf{R}^{(l)}_{\mathrm{out}}]_{c,p}\right| ,
\end{equation}
where $\mathbf{R}^{(l)}_{\mathrm{out}}=\mathbf{Z}^{(l)}_{\mathrm{out}}\odot\frac{\partial \mathcal{L}_{\mathrm{G}}}{\partial \mathbf{Z}^{(l)}_{\mathrm{out}}}$, $C^{(l)}$ and $P^{(l)}$ denote the number of feature channels and the number of elements of each feature map of the $l$th layer, respectively. Then $[\mathbf{R}^{(l)}_{\mathrm{out}}]_{c,p}$ indicates the output importance of the $p$th position of the $c$th feature map of the $l$th layer. It is noted that the layer out $\mathbf{Z}^{(l)}_{\mathrm{out}}$ is determined by not only the $l$th layer transformation but also the previous layer transformations. So $\bar{r}^{(l)}_{\mathrm{out}}$ focuses on revealing the incremental contribution and inheritance effect between the $l$th layer and previous layers with respect to the objective function. To further isolate the importance of the $l$th layer itself, the feature variation between the input and output of the $l$th layer should be considered, which is expressed as
\begin{equation}
	\Delta \mathbf{Z}^{(l)}	= \mathbf{Z}^{(l)}_{\mathrm{out}} -	\mathbf{Z}^{(l)}_{\mathrm{in}}.
\end{equation}
Then the transformation importance of the $l$th layer is written as
\begin{equation}
	\bar{r}^{(l)}_{\mathrm{tran}} = \frac{1}{C^{(l)} P^{(l)}}\sum_{c=1}^{C^{(l)}}\sum_{p=1}^{P^{(l)}}\left|[\Delta \mathbf{R}^{(l)}]_{c,p}\right|  ,
\end{equation}
where $\Delta \mathbf{R}^{(l)}=\Delta \mathbf{Z}^{(l)}\odot\frac{\partial \mathcal{L}_{\mathrm{G}}}{\partial \mathbf{Z}^{(l)}_{\mathrm{out}}}$. Similarly, $[\Delta \mathbf{R}^{(l)}]_{c,p}$ measures the transformation importance of the $p$th position of the $c$th feature map of the $l$th layer. Compared with $\bar{r}^{(l)}_{\mathrm{out}}$, $\bar{r}^{(l)}_{\mathrm{tran}}$ mainly reflects the individual contribution of the $l$th layer with respect to the objective function. Therefore, the higher $\bar{r}^{(l)}_{\mathrm{out}}$ means that the corresponding layer is more important for maintaining the task-relevant representation. On the other hand, the higher $\bar{r}^{(l)}_{\mathrm{tran}}$ means that the corresponding layer has the higher impact on the attribution objective function. By jointly considering $\bar{r}^{(l)}_{\mathrm{out}}$ and $\bar{r}^{(l)}_{\mathrm{tran}}$, the layer fine-tuning strategy will be robust to different scenarios and cases.

Let $Q^{(l)}_{\mathrm{out}}$ and $Q^{(l)}_{\mathrm{tran}}$ respectively denote the rankings of the $l$th layer with respect to $\bar{r}^{(l)}_{\mathrm{out}}$ and $\bar{r}^{(l)}_{\mathrm{tran}}$ in the ascending order. Then the overall ranking of the $l$th layer is given by
\begin{equation}
	\label{GLA_rank}
	Q^{(l)} = Q^{(l)}_{\mathrm{out}} +  \alpha Q^{(l)}_{\mathrm{tran}},
\end{equation}
where $\alpha$ controls proportions of the two types of importance. By arranging $Q^{(l)}$ in the ascending order, the first $N_{\mathrm{FT}}$ layers with the good inheritance representation ability and individual representation ability of the layer.

\section{CRLB of Sensing-aided Channel Estimation}

In ISAC systems, sensing-aided channel estimation is a general idea that can be carried out via different methods. In this section, the CRLB of sensing-aided channel estimation is derived without considering the specific implementation methods. The CRLB can be used to demonstrate how the radar sensing information impacts the theoretical bound of channel estimation and can act as a reference bound to evaluate the performance of CM-CEFM.

The radar echo signal contains the position information of those overlapped scatterers, i.e., $\phi_l$ and $r_l$, for $l=1,\ldots,X$. The communication channel in (\ref{eqn_hC}) is determined by parameters $\phi_l$, $r_l$, and $g_l$ for $l=1,\ldots,L$. Then let
\setlength{\arraycolsep}{0.1em}
\begin{eqnarray}
	\label{para_vec}
	\boldsymbol{\vartheta}&&=\left[\boldsymbol{\phi}_{\mathrm{O}}; \mathbf{r}_{\mathrm{O}}; \Re\{\mathbf{g}_{\mathrm{O}}\}; \Im\{\mathbf{g}_{\mathrm{O}}\}; \boldsymbol{\phi}_{\mathrm{I}}; \mathbf{r}_{\mathrm{I}}; \Re\{\mathbf{g}_{\mathrm{I}}\}; \Im\{\mathbf{g}_{\mathrm{I}}\}\right] \in \mathbb{R}^{4L}\nonumber\\
	&&
\end{eqnarray}
represent the parameter vector connecting the radar echo signal and the communication channel. Specifically, $\boldsymbol{\phi}_{\mathrm{O}} \in \mathbb{R}^{X}$, $\mathbf{r}_{\mathrm{O}} \in \mathbb{R}^{X}$, and $\mathbf{g}_{\mathrm{O}} \in \mathbb{C}^{X}$ denote the AoA, distance, and path gain vectors corresponding to the overlapped scatterers, while $\boldsymbol{\phi}_{\mathrm{I}} \in \mathbb{R}^{L-X}$, $\mathbf{r}_{\mathrm{I}} \in \mathbb{R}^{L-X}$, and $\mathbf{g}_{\mathrm{I}} \in \mathbb{C}^{L-X}$ correspond to the individual scatterers.
Then the Fisher information matrix (FIM) of $\boldsymbol{\vartheta}$ considering both the pilot and echo signals can be expressed as
\setlength{\arraycolsep}{0.1em}
\begin{eqnarray}
	\label{FisherMatrix}
	\mathbf{J}&&=-\mathbb{E}\left[ \frac{\partial^2 \ln p(\mathbf{y};\boldsymbol{\vartheta})}{\partial^2 \boldsymbol{\vartheta}}\right]\nonumber\\
	&& \overset{(a)} = -\mathbb{E}\left[ \frac{\partial^2 \ln p(\mathbf{y}_\mathrm{c};\boldsymbol{\vartheta})}{\partial^2 \boldsymbol{\vartheta}}\right] -\mathbb{E}\left[ \frac{\partial^2 \ln p(\mathbf{y}_\mathrm{r};\boldsymbol{\vartheta})}{\partial^2 \boldsymbol{\vartheta}}\right]\nonumber\\
	&& = \mathbf{J}_\mathrm{c}+\mathbf{J}_\mathrm{r},
\end{eqnarray}
where $p(\mathbf{y};\boldsymbol{\vartheta})$, $p(\mathbf{y}_\mathrm{c};\boldsymbol{\vartheta})$, and $p(\mathbf{y}_\mathrm{r};\boldsymbol{\vartheta})$ denote the joint probability density functions of the total received signal $\mathbf{y}$ and $\boldsymbol{\vartheta}$, $\mathbf{y}_\mathrm{c}$ and $\boldsymbol{\vartheta}$, $\mathbf{y}_\mathrm{r}$ and $\boldsymbol{\vartheta}$, respectively. In (\ref{FisherMatrix}), ($a$) holds true based on $p(\mathbf{y};\boldsymbol{\vartheta})= p(\mathbf{y}_\mathrm{c};\boldsymbol{\vartheta})p(\mathbf{y}_\mathrm{r};\boldsymbol{\vartheta})$ since the received pilot signal and radar echo signal are independent observations. Specifically, $p(\mathbf{y}_\mathrm{c};\boldsymbol{\vartheta})$ and $p(\mathbf{y}_\mathrm{r};\boldsymbol{\vartheta})$ can be respectively expressed as
\begin{eqnarray}
	\label{PDF_c}
	p(\mathbf{y}_\mathrm{c};\boldsymbol{\vartheta})=\frac{1}{(\pi \sigma_{\mathrm{c}}^2)^M}e^{-\frac{\|\mathbf{y}_\mathrm{c}-\mathbf{m}_\mathrm{c}\|^2}{\sigma_{\mathrm{c}}^2}},
\end{eqnarray}
\begin{eqnarray}
	\label{PDF_r}
	p(\mathbf{y}_\mathrm{r};\boldsymbol{\vartheta})=\frac{1}{(\pi \sigma_{\mathrm{r}}^2)^M}e^{-\frac{\|\mathbf{y}_\mathrm{r}-\mathbf{m}_\mathrm{r}\|^2}{\sigma_{\mathrm{r}}^2}},
\end{eqnarray}
where $\mathbf{m}_\mathrm{c}$ and $\mathbf{m}_\mathrm{r}$ denote the expectation of $\mathbf{y}_\mathrm{c}$ and $\mathbf{y}_\mathrm{r}$ over the AWGN therein, and can be expressed as
\begin{eqnarray}
	\label{mean_com}
	\mathbf{m}_\mathrm{c} = \mathbb{E}[\mathbf{y}_\mathrm{c}] = \sqrt{\frac{M P_\mathrm{c}}{L}} \sum_{l=1}^{L} g_l \mathbf{a}(\phi_l, r_l)x_\mathrm{c},
\end{eqnarray}
\setlength{\arraycolsep}{0.1em}
\begin{eqnarray}
	\label{mean_rad}
	\mathbf{m}_\mathrm{r}&& = \mathbb{E}[\mathbf{y}_\mathrm{r}] = \sqrt{P_\mathrm{r}}\sum_{k=1}^{K} s_k \mathbf{a}(\theta_k, v_k) \mathbf{a}^\mathrm{H}(\theta_k, v_k)\mathbf{x}_\mathrm{r}\nonumber\\
	&&=\sqrt{P_\mathrm{r}}\sum_{l=1}^{X} s_l \mathbf{a}(\phi_l, r_l) \mathbf{a}^\mathrm{H}(\phi_l, r_l)\mathbf{x}_\mathrm{r} \nonumber\\
	&&\quad + \sqrt{P_\mathrm{r}}\sum_{k=X+1}^{K} s_k \mathbf{a}(\theta_k, v_k) \mathbf{a}^\mathrm{H}(\theta_k, v_k)\mathbf{x}_\mathrm{r}.
\end{eqnarray}
Then the FIMs of the pilot signal and echo signal are respectively given by
\begin{eqnarray}
	\label{FisherMatrix_com}
	\mathbf{J}_\mathrm{c} = \frac{2}{\sigma_{\mathrm{c}}^2} \mathrm{Re}\left(\frac{\partial \mathbf{m}_\mathrm{c}^{H}}{\partial \boldsymbol{\vartheta}} \frac{\partial \mathbf{m}_\mathrm{c}}{\partial \boldsymbol{\vartheta}} \right) ,
\end{eqnarray}
\begin{eqnarray}
	\label{FisherMatrix_rad}
	\mathbf{J}_\mathrm{r} = \frac{2}{\sigma_{\mathrm{r}}^2} \mathrm{Re}\left(\frac{\partial \mathbf{m}_\mathrm{r}^{H}}{\partial \boldsymbol{\vartheta}} \frac{\partial \mathbf{m}_\mathrm{r}}{\partial \boldsymbol{\vartheta}} \right) .
\end{eqnarray}
According to (\ref{mean_rad}), we have $\frac{\partial \mathbf{m}_\mathrm{r}}{\partial \Re\{\mathbf{g}_{\mathrm{O}}\}}=\frac{\partial \mathbf{m}_\mathrm{r}}{\partial \Im\{\mathbf{g}_{\mathrm{O}}\}}=\mathbf{0}\in \mathbb{C}^{M \times X}$ and $\frac{\partial \mathbf{m}_\mathrm{r}}{\partial \boldsymbol{\phi}_{\mathrm{I}}}=\frac{\partial \mathbf{m}_\mathrm{r}}{\partial \mathbf{r}_{\mathrm{I}}}=\frac{\partial \mathbf{m}_\mathrm{r}}{\partial \Re\{\mathbf{g}_{\mathrm{I}}\}}=\frac{\partial \mathbf{m}_\mathrm{r}}{\partial \Im\{\mathbf{g}_{\mathrm{I}}\}}=\mathbf{0}\in \mathbb{C}^{M \times (L-X)}$, which leads to $\frac{\partial \mathbf{m}_\mathrm{r}}{\partial \boldsymbol{\vartheta}}=[\frac{\partial \mathbf{m}_\mathrm{r}}{\partial \boldsymbol{\phi}_{\mathrm{O}}}, \frac{\partial \mathbf{m}_\mathrm{r}}{\partial \mathbf{r}_{\mathrm{O}}}, \mathbf{0}]$ with $\mathbf{0}\in \mathbb{C}^{M \times (4L-2X)}$. With the FIM $\mathbf{J}$ obtained, the CRLB of the MSE of $\mathbf{h}_\mathrm{c}$ is given by \cite{S. M. Kay}
\begin{eqnarray}
	\label{CRLB}
	\mathrm{CRLB}_{\mathrm{MSE}}=\mathrm{tr}(\mathbf{B}\mathbf{J}^{-1}\mathbf{B}^{H}),
\end{eqnarray}
where $\mathbf{B}=\frac{\partial \mathbf{h}_\mathrm{c}}{\partial \boldsymbol{\vartheta}} \in \mathbb{C}^{M \times 4L}$ is the transformation matrix.

\section{Simulation Results}

In this section, simulation results are presented to validate the effectiveness of the proposed CM-CEFM as well as to visualize the explainability of CM-CEFM.

\subsection{Simulation Setup}

The simulation parameters are configured as follows: the number of BS antennas is $M=256$ with a wavelength of $\lambda=0.01$ m. For both sensing and communication channels, the angles $\phi_l, \theta_k$ are uniformly distributed in $\mathcal{U}(-\pi/2, \pi/2)$, while the distances $r_l, v_k$ follow a uniform distribution $\mathcal{U}(10, 80)$ meters. The training, validation, and testing datasets consist of $45,000$, $5,000$, and $2,000$ samples, respectively. The NMSE, defined as $\mathbb{E}\{ \|{{\mathbf{h}}}_\mathrm{c} - \hat{{\mathbf{h}}}\|_\mathrm{c}^2\} / \mathbb{E}\{\|{{\mathbf{h}}}_\mathrm{c}\|^2\}$, is adopted to evaluate the estimation performance. In this work, the smallest version of GPT-2 with a feature dimension of $d = 768$ is employed. For downstream processing, only the last two Transformer layers are fine-tuned. The CM-CEFM contains $17$M trainable parameters and $109$M frozen parameters during training. The network was trained with a batch size of 64 for 100 epochs using the Adam optimizer. The initial learning rate was set to $10^{-3}$ and reduced to $0.1$ times its current value when the validation loss did not decrease for 10 consecutive epochs, with a minimum learning rate of $10^{-6}$. The proposed CM-CEFM is compared with traditional LS estimation, LMMSE estimation, P-SOMP \cite{M. Cui}, mixed attention Transformer based channel estimation neural network (MAT-CENet) \cite{S. Li}, more-information-assisted generative adversarial network (MIA-GAN) \cite{S. Luan}, score-based generative models (SGM) \cite{M. Arvinte}, cross-attention Transformer based channel estimation network (CAT-CENet) \cite{P. Dong_Sensing}, and LLM-based sensing-assisted channel estimator (LLM-SCE) \cite{J. He_WCL}.

\subsection{Visualization of Explainability}

In this subsection, the explainability analyzed in Section~IV is visualized to demonstrate its effect on revealing the mechanism of sensing-aided channel estimation and guiding the network fine-tuning.

\begin{figure}[t]
	\centering
	\includegraphics[width=0.45\textwidth]{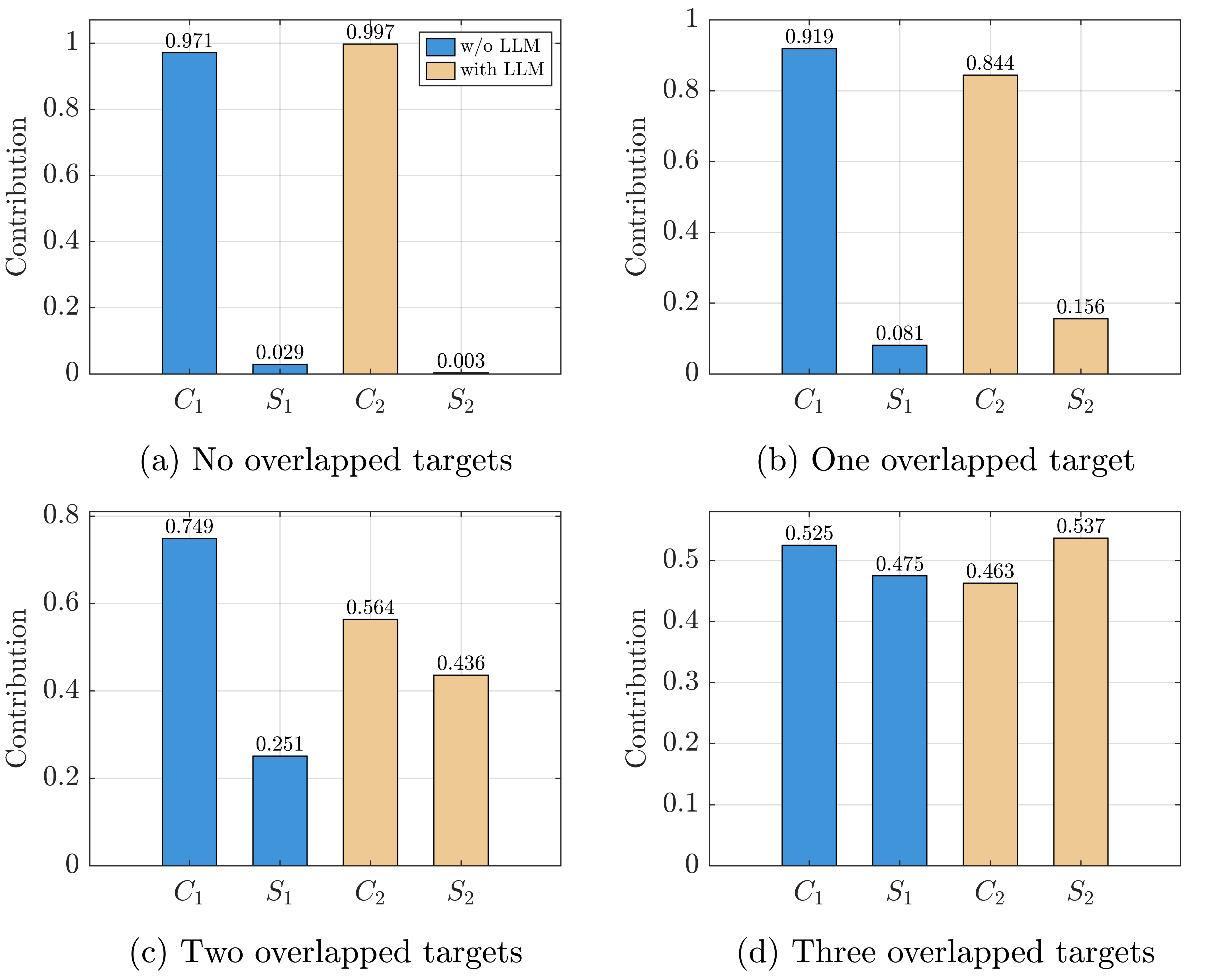}  
	\caption{SHAP-based input contribution visualization for CM-CEFM and ablation model under different numbers of overlapped targets with $L=K=3$: (a) $X=0$. (b) $X=1$. (c) $X=2$. (d) $X=3$.}
	\label{Fig5}
\end{figure} 

\subsubsection{SHAP-Based Modality Contribution Analysis}
Fig.~\ref{Fig5} visualizes the contributions of the input modalities of CM-CEFM under different numbers of overlapped targets based on SHAP, a tractable input attribution method \cite{S. Lundberg}. In each subfigure, the indices ``C" and ``S" of the horizontal axis denote the communication pilot input and the sensing echo input, respectively. The blue bar ``w/o LLM" denotes an ablation model by removing the LLM module from CM-CEFM while the yellow bar ``with LLM" denotes the original CM-CEFM. The value of contribution ranges in the interval $[0,1]$.

In Fig.~\ref{Fig5}(a) without overlapped targets, the communication pilot modality contributes almost all the information for channel estimation. The contributions of the communication pilot and radar echo are $0.971$ and $0.029$ for the ablation model while their contributions are $0.997$ and $0.003$ for CM-CEFM. Compared with the ablation model, CM-CEFM is more capable of distinguishing whether the radar echo input is useful for channel estimation or not. As the number of overlapped targets increases to one, i.e., $X=1$, the contribution of the radar echo input becomes non-negligible, especially for CM-CEFM. This means that the radar echo input comes into playing the role of providing the angle and distance information of that overlapped scatterers for the estimated channel. In Fig.~\ref{Fig5}(c) with two overlapped targets, the contribution of the radar echo input continues to increase and becomes comparable with the contribution of the communication pilot for CM-CEFM. When all scatterers are overlapped with targets, the contribution of the radar echo surpass that of the communication pilot. This means that the radar echo input dominates the feature extraction of the angles and distances of overlapped scatterers, although the communication pilot also contains all this angle and distance information.

To sum up, two insights can be drawn from the Fig.~\ref{Fig5}: 1) By using the LLM module, CM-CEFM is more capable of distinguishing and exploiting the position information of overlapped scatterers hidden in the radar echo input. 2) The communication pilot input and radar echo input have their respective roles in channel estimation. The radar echo input dominates the feature extraction of the angles and distances of overlapped scatterers while the communication pilot input provides the other information of path gains, angles and distances that isn't contained in the radar echo input.

\subsubsection{GLA-Based Fine-tuning Strategy}

\begin{figure}[t!]
	\centering
	\includegraphics[width=0.45\textwidth]{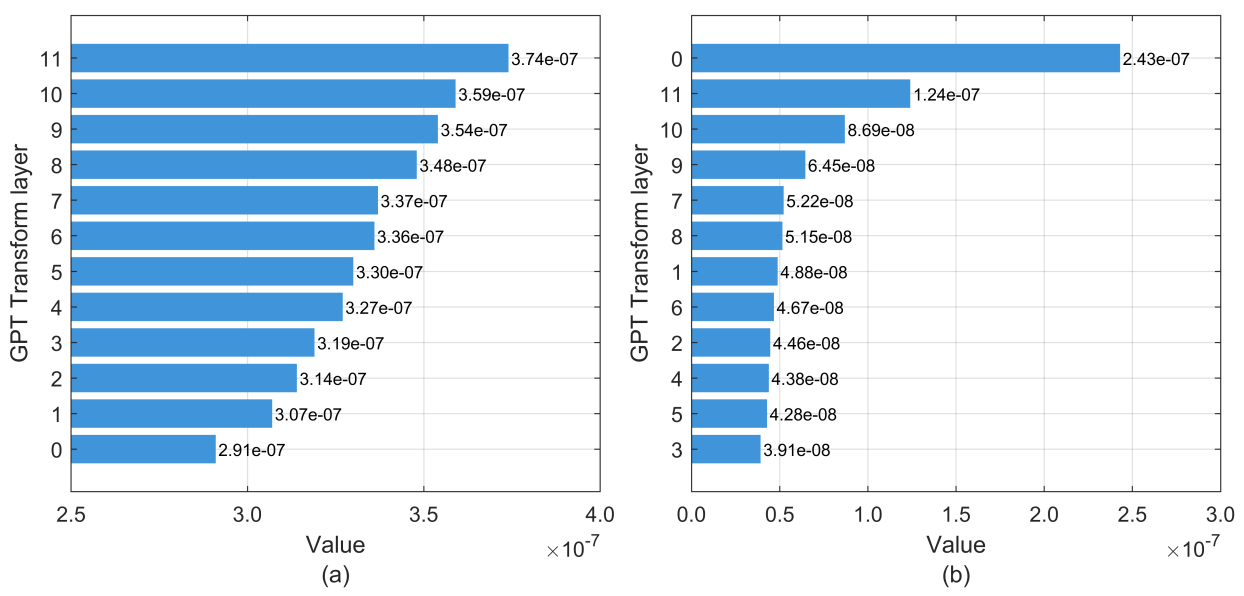}
	\caption{GLA-based layer contribution visualization for GPT Transformer layers under the fully-frozen condition. (a) Distribution of $\bar{r}^{(l)}_{\mathrm{out}}$. (b) Distribution of $\bar{r}^{(l)}_{\mathrm{tran}}$.}
	\label{Fig6}
\end{figure}

Fig.~\ref{Fig6} shows the GLA-based layer contribution visualization for GPT Transformer layers. As shown in Fig.~\ref{Fig6}(a) and (b), the distributions of $\bar{r}^{(l)}_{\mathrm{out}}$ and $\bar{r}^{(l)}_{\mathrm{tran}}$ across layers are illustrated under the fully-frozen condition. From the results, $\bar{r}^{(l)}_{\mathrm{out}}$ increases with the layer depth and peaks at Layer 11, indicating that deeper layers have the better ability of  inheritance representation influencing the final prediction. Although Layer 0 exhibits the highest $\bar{r}^{(l)}_{\mathrm{tran}}$, its $\bar{r}^{(l)}_{\mathrm{out}}$ is the lowest, reflecting its role of organizing general and foundational features rather than task-specific representations. Overall, Layers 10 and 11 with both high $\bar{r}^{(l)}_{\mathrm{out}}$ and high $\bar{r}^{(l)}_{\mathrm{tran}}$ possess the superiority combining the  inheritance representation ability and individual representation ability. Therefore, with $N_{\mathrm{FT}}=2$, Layers 10 and 11 are selected to be fine-tuned according to (\ref{GLA_rank}).

\begin{figure}[t!]
	\centering
	\includegraphics[width=0.43\textwidth]{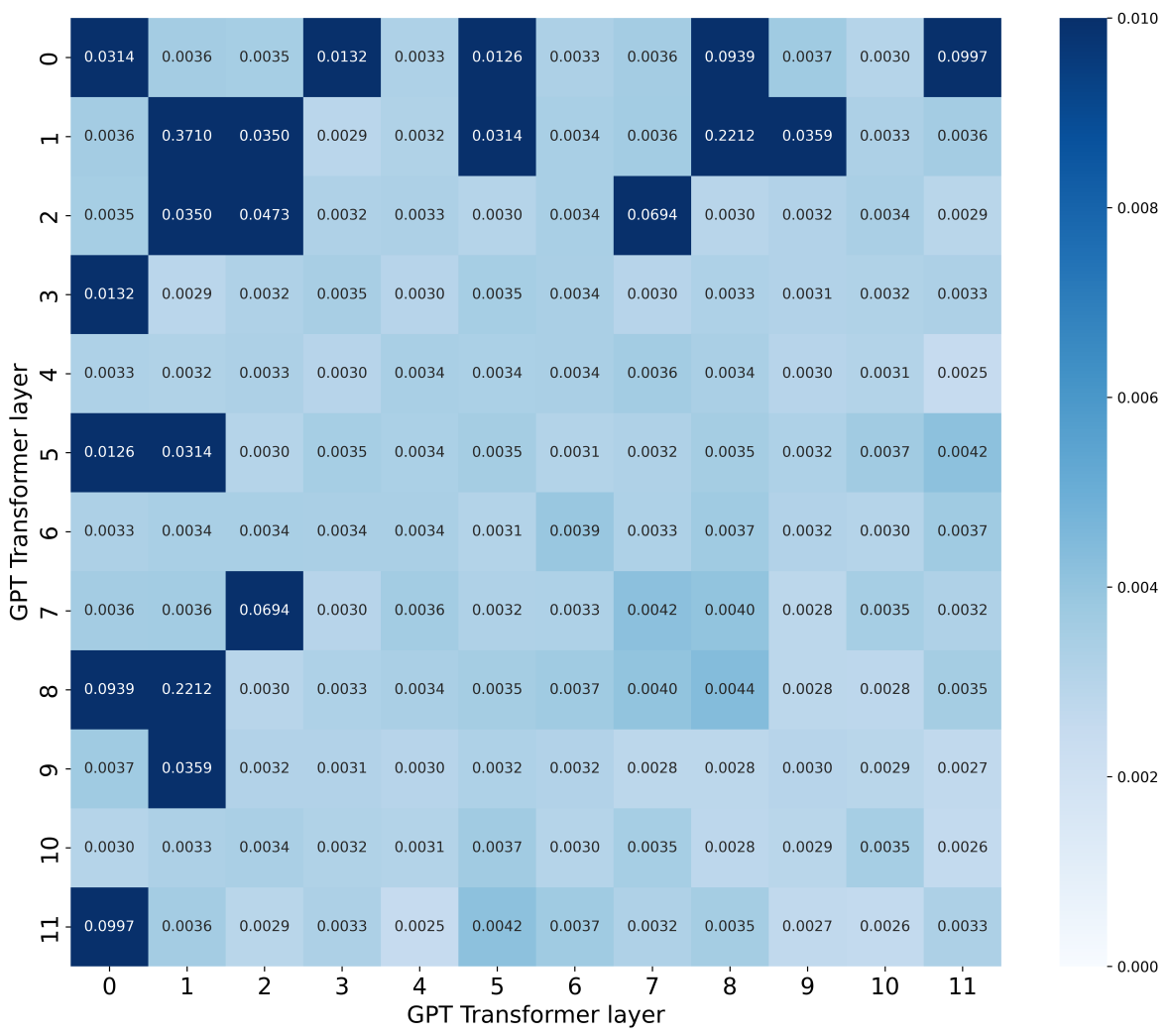}
	\caption{NMSE heatmap under different fine-tuning layer combinations for GPT Transformer layers with $X=L=3$ and SNR$=15$ dB.}
	\label{Fig7}
\end{figure}

Fig.~\ref{Fig7} presents the NMSE heatmap under different fine-tuning layer combinations for GPT Transformer layers with $X=L=3$ and SNR$=15$ dB. The $(i,j)$th element in the heatmap denote the NMSE performance via fine-tuning the $i$th and $j$th GPT Transformer layers and only one layer is fine-tuned if $i=j$. From Fig.~\ref{Fig7}, the combinations including shallow layers are prone to degenerate the performance. In contrast, it is safe and robust to adopt the combinations including both deep layers, although some other combinations including one deep layer and one middle layer can also achieve the decent performance. The NMSE heatmap coincides with the fine-tuning criteria drawn in Fig.~\ref{Fig6} and thus validates the GLA-based fine-tuning strategy.

\subsection{NMSE Performance}

\begin{figure}[t]
	\centering
	\includegraphics[width=0.43\textwidth]{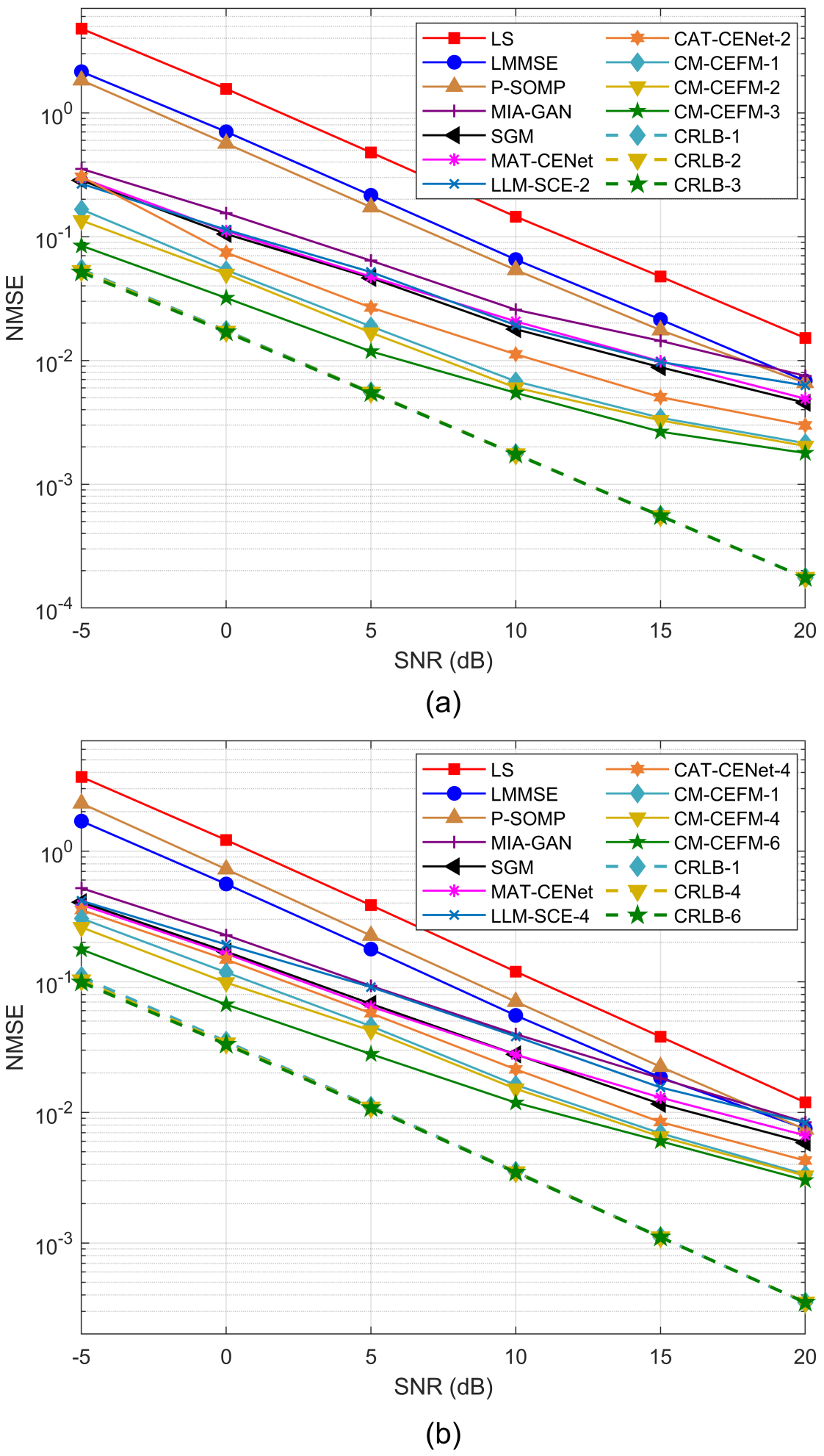}  
	\caption{NMSE performance versus SNR for the proposed CM-CEFM and baseline schemes. (a) $L = K=  3$. (b) $L = K=6$.}
	\label{Fig8}
\end{figure}

\begin{table}[t]
	\centering
	\caption{Comparison of Network Parameters And Inference Time}
	\label{tab:complexity}	
	\begin{tabular}{c|cc}
		\toprule[1pt]
		\diagbox{Scheme}{Metric} & \makecell{Trainable / Total \\ Parameters (M)} & \makecell{Inference \\ time (ms)} \\
		\midrule
		LMMSE      & 0/0          & 0.293  \\
		P-SOMP     & 0/0          & 12.24 \\
		MIA-GAN    & 18.83/18.84  & 1.139  \\
		SGM        & 2.55/2.55    & 0.302  \\
		MAT-CENet  & 2.38/2.38    & 0.335  \\
		CAT-CENet  & 2.48/2.48    & 0.731  \\
		LLM-SCE    & 1.07/124.71  & 2.467 \\
		CM-CEFM    & 17.56/127.03 & 2.575  \\
		\bottomrule[1pt]
	\end{tabular}
\end{table}

Fig.~\ref{Fig8} compares the NMSE performance of the proposed CM-CEFM with baseline schemes under cases of $L =K= 3$ and $L =K= 6$. The notations of ``CM-CEFM-$X$" , ``LLM-SCE-$X$", and ``CAT-CENet-$X$" denote the corresponding schemes under the case of $X$ overlapped scatterers with $X \in \{1,2,3\}$ in Fig.~\ref{Fig8}(a) and $X \in \{1,4,6\}$ in Fig.~\ref{Fig8}(b). Accordingly, ``CRLB-$X$" presents the corresponding estimation lower bound for unbiased estimators and acts as a reference bound to evaluate the performance of CM-CEFM and baseline schemes. From the two subfigures, CM-CEFM performs best among all schemes. DL-based schemes achieve the generally better performance than traditional estimators. e.g., LS, LMMSE, and P-SOMP, especially at the low and medium SNR regions. Compared with the single-modal networks including MIA-GAN, SGM, MAT-CENet, CM-CEFM significantly outperforms them even with only one overlapped scatterers. Compared with the multimodal networks including LLM-SCE and CAT-CENet, CM-CEFM has the significant superiority over LLM-SCE. Although CAT-CENet achieves the relatively satisfactory performance by exploiting the sensing information, there still exists a non-trivial gap between it and CM-CEFM. Furthermore, CM-CEFM can directly utilize the raw radar echo signal and thus is more feasible. The advantages of CM-CEFM mainly benefit from the network elaboration, LLM incorporation, and utilization of the overlapping property. The CRLBs with different $X$ are almost same since the radar echo observation doesn't provide the additional information that is not contained in the communication pilot observation. CM-CEFM achieves the closest performance to the CRLB, especially at the low SNR. As $L$ is increased from $3$ to $6$, the NMSE performance is generally degraded since there are more unknown channel parameters to estimate implicitly by CM-CEFM.
Table~\ref{tab:complexity} further compares the number of network parameters and inference time of CM-CEFM and baseline schemes. Due to the embedding of LLM, the total numbers of parameters of CM-CEFM and LLM-SCE are comparable and significantly larger than other networks. However, the inference time gap between these DL-based schemes is not as significant as the total parameter gap. Due to the iterative process, P-SOMP consumes the much more inference time than other schemes. Therefore, CM-CEFM achieves the best estimation accuracy with the acceptable processing latency.

\begin{figure}[t]
	\centering
	\includegraphics[width=0.45\textwidth]{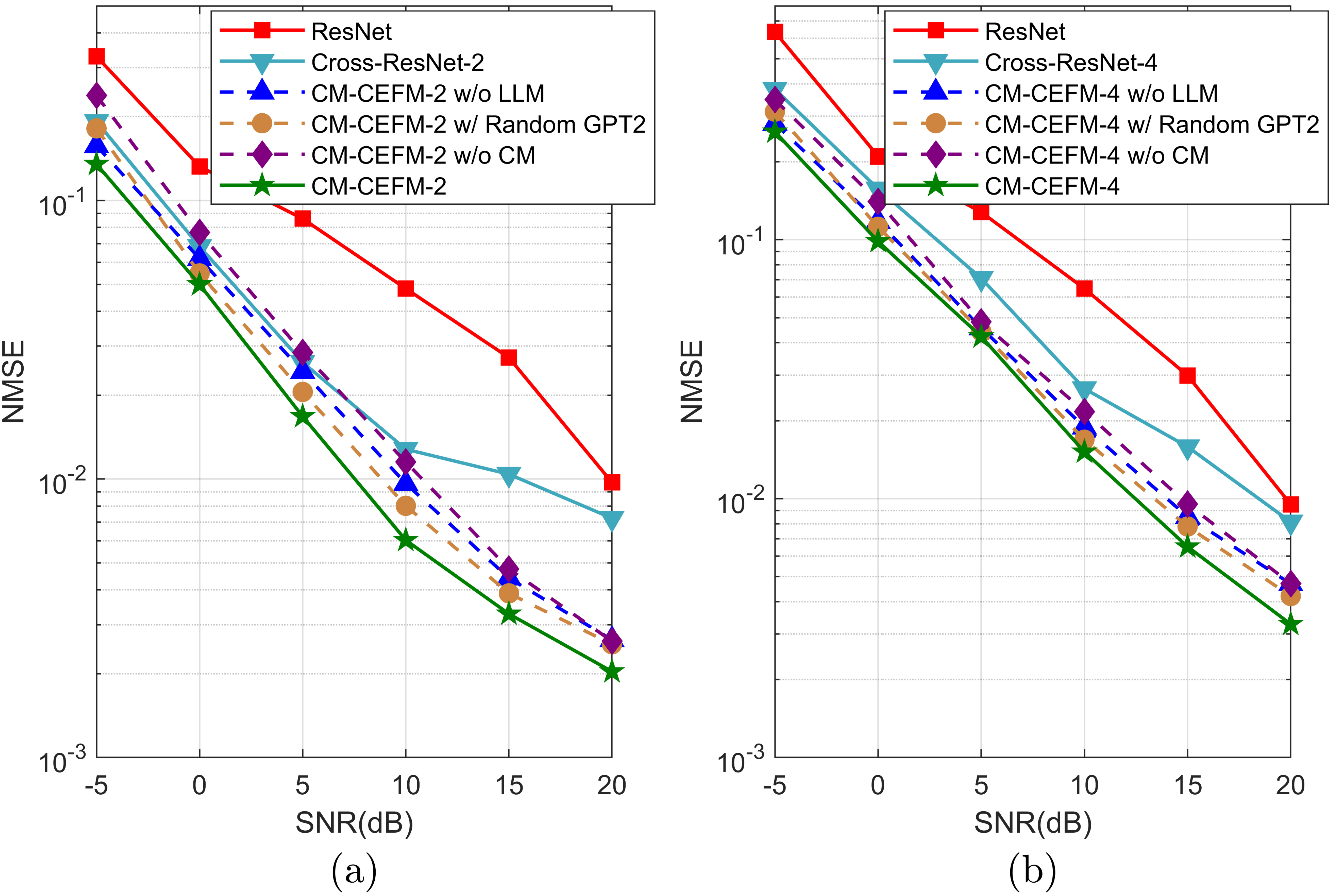}  
	\caption{NMSE performance versus SNR for the proposed CM-CEFM and its ablation models. (a) $L = K=  3$. (b) $L = K=6$.}
	\label{Fig9}
\end{figure} 

Fig.~\ref{Fig9} shows the NMSE performance of the proposed CM-CEFM and its ablation models under cases of $L =K= 3$ and $L =K= 6$. Specifically, ``ResNet" is a residual network containing the same number of trainable parameters as CM-CEFM and acts as the most basic ablation model since CM-CEFM applies the overall residual structure. ``Cross-ResNet-$X$" denotes the ablation model replacing the LLM module of CM-CEFM with a residual network containing the same number of trainable parameters as the LLM module. ``CM-CEFM-$X$ w/o LLM" denotes the ablation model removing the LLM module while ``CM-CEFM-$X$ w/ Random GPT2" denotes the ablation model using random initialized parameters, instead of pre-trained parameters, of GPT-2. In addition, ``CM-CEFM-$X$ w/o CM" denotes the single-modal ablation model without the CM function, i.e., removing the sensing branch and the multimodal embedding module. Among all ablation models, ``CM-CEFM-$X$ w/ Random GPT2" achieves the best performance, but still has a non-trivial gap compared with the original ``CM-CEFM-$X$", which demonstrates the benefit of using pre-trained parameters of GPT-2. The performance of ``CM-CEFM-$X$ w/o LLM" is further degraded but better than ``Cross-ResNet-$X$", revealing the benefit of using the structure of GPT-2. ``CM-CEFM-$X$ w/o CM" is the third-best ablation model, thus demonstrating the more crucial role of the CM mechanism.

\begin{figure}[t]
	\centering
	\includegraphics[width=0.45\textwidth]{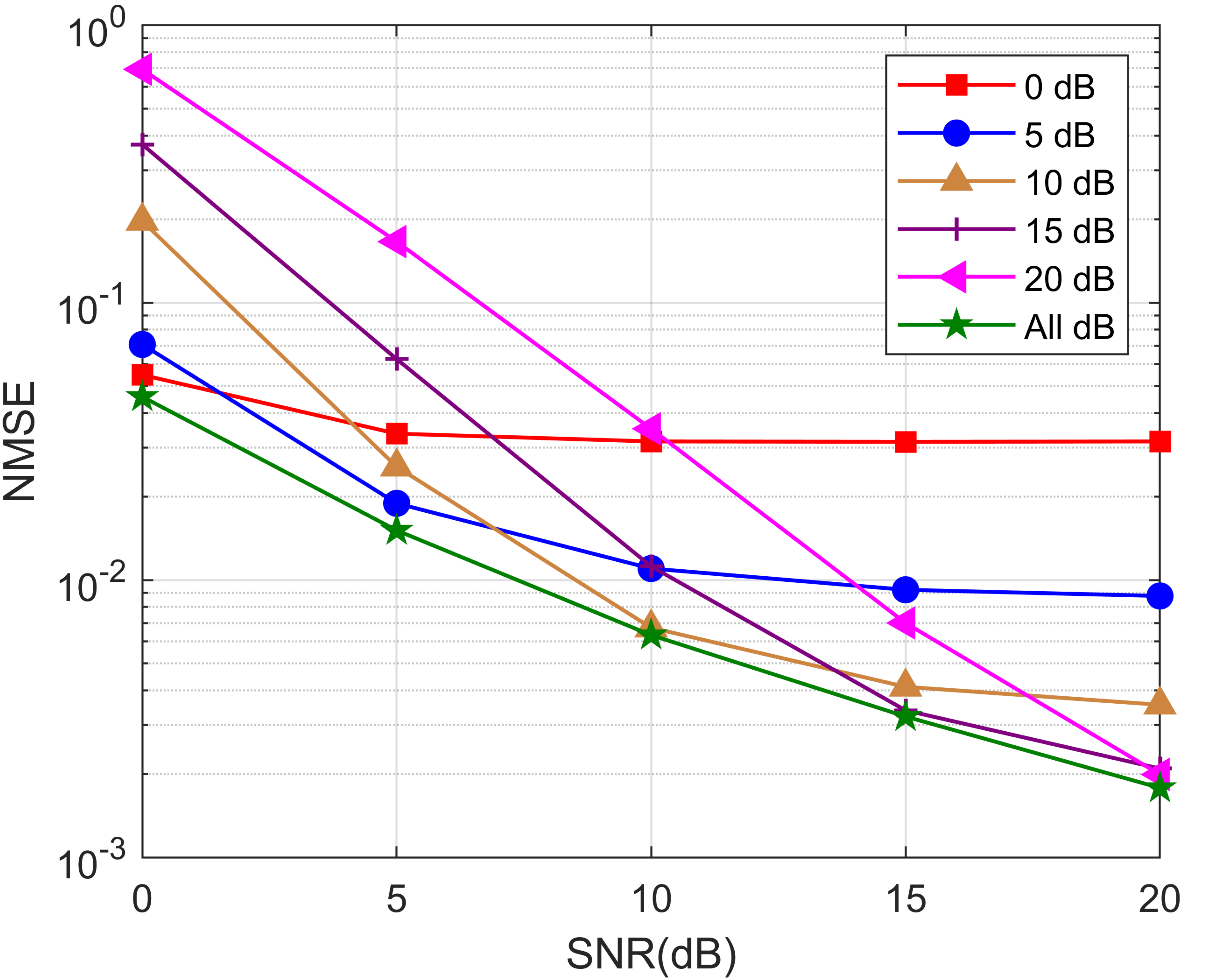}  
	\caption{NMSE performance versus SNR for CM-CEFM trained with different SNRs under the case of $L=3$ and $X=1$.}
	\label{Fig10}
\end{figure} 

Fig.~\ref{Fig10} shows the NMSE performance versus SNR for CM-CEFM trained with different SNRs under the case of $L=3$ and $X=1$. Compared to CM-CEFM trained with the single-SNR dataset, ``All dB" means that CM-CEFM is trained based on the synthetic dataset with only one fifth of the single-SNR dataset for each SNR. That is, the total amount of training data of ``All dB" is same as the single-SNR dataset. For CM-CEFM trained with the single-SNR dataset, it achieves good performance at the matched SNR value while underperforms at other SNR values, demonstrating its limited generalization capability in the cross-SNR testing. In contrast, CM-CEFM trained with the synthetic dataset outperforms the exclusive model trained for the single SNR consistently across all SNRs, which validates the effectiveness of the proposed training strategy.

\begin{figure}[t]
	\centering
	\includegraphics[width=0.45\textwidth]{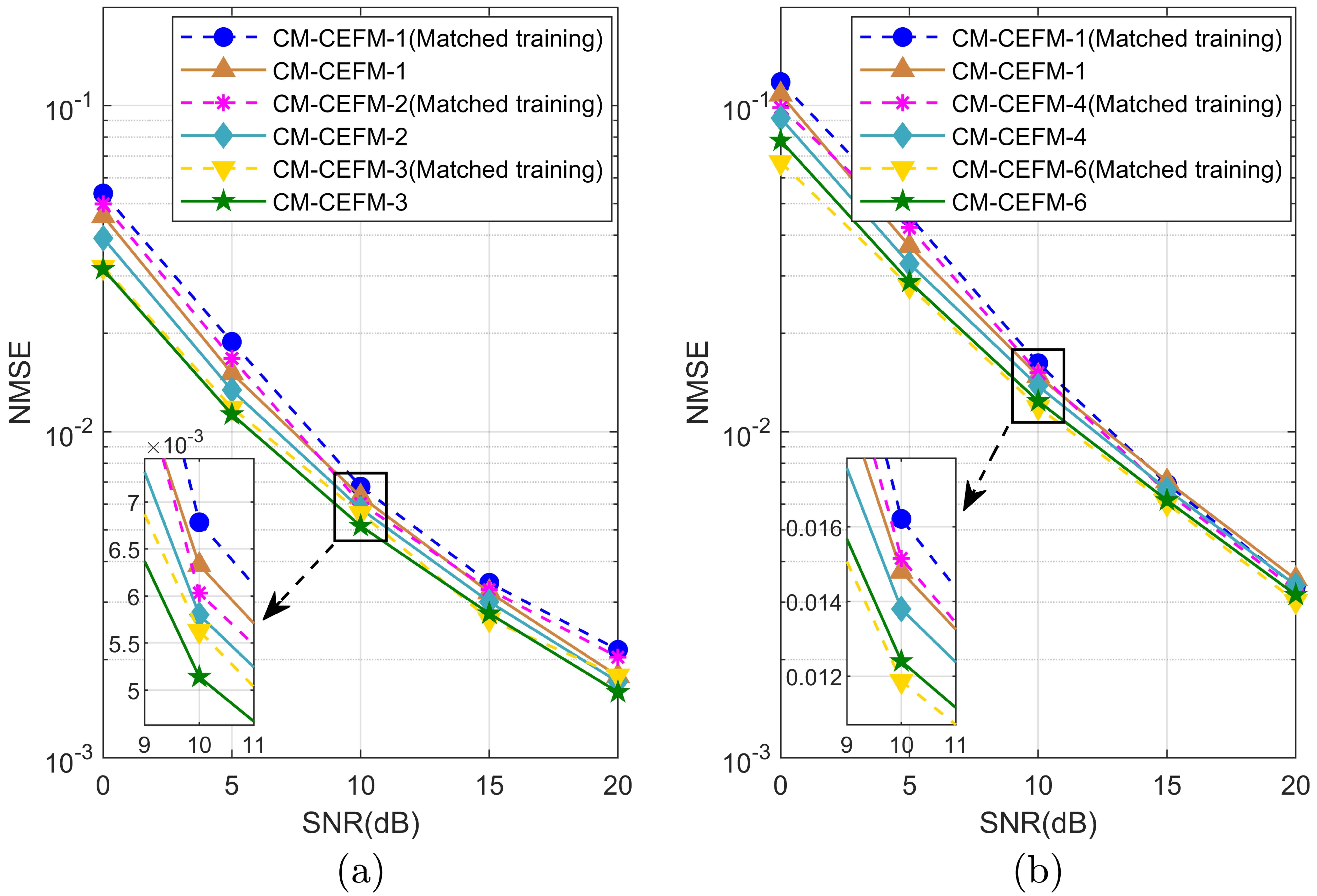}  
	\caption{NMSE performance versus SNR for CM-CEFM trained with numbers of overlapped scatterers. (a) $L = K = 3$. (b) $L = K = 6$.}
	\label{Fig11}
\end{figure} 

Fig.~\ref{Fig11} shows the NMSE performance versus SNR for CM-CEFM trained with numbers of overlapped scatterers under cases of $L =K= 3$ and $L =K= 6$. Specifically, ``CM-CEFM-$X$ (Matched training)" means that CM-CEFM is trained and tested with the same number of overlapped scatterers while ``CM-CEFM-$X$" means that CM-CEFM is trained with the synthetic dataset including different scenarios and then tested with the specific number of overlapped scatterers, for  $X=1,2,3$ in Fig.~\ref{Fig11}(a) and $X=1,4,6$ in Fig.~\ref{Fig11}(b). That is, ``CM-CEFM-$X$" with different values of $X$ is actually a unified model while ``CM-CEFM-$X$ (Matched training)" denotes multiple exclusive models corresponding to $X$. As mentioned in Section III.B, the scenarios include different testing SNRs and different numbers of overlapped scatterers. In only a few scenarios, CM-CEFM trained with the synthetic dataset causes the negligible performance loss compared with its matched training model while performing better in most scenarios.

\begin{figure}[t]
	\centering
	\includegraphics[width=0.45\textwidth]{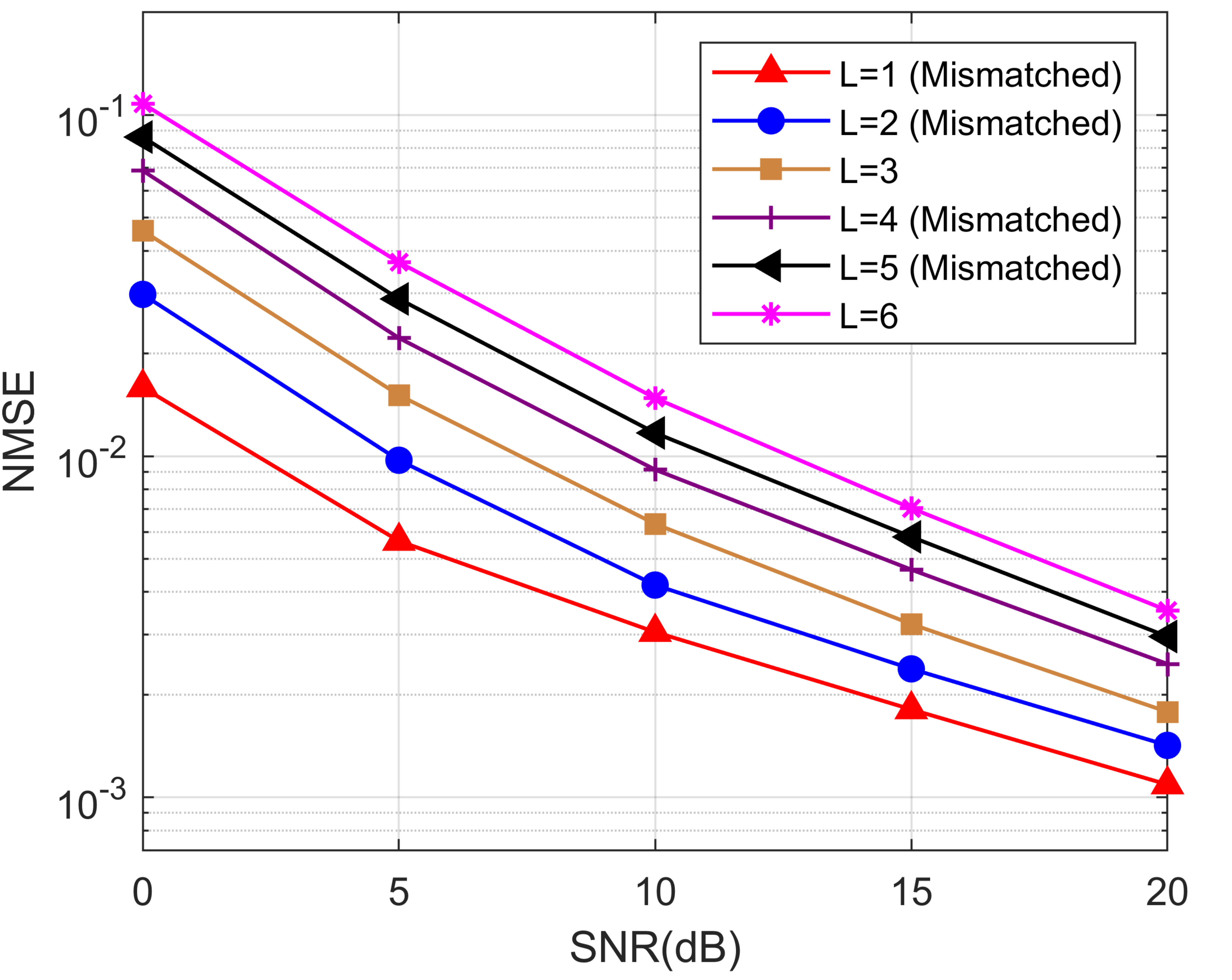}  
	\caption{NMSE performance of CM-CEFM in unseen scenarios with different numbers of paths.}
	\label{Fig12}
\end{figure} 

\begin{figure}[t]
	\centering
	\includegraphics[width=0.45\textwidth]{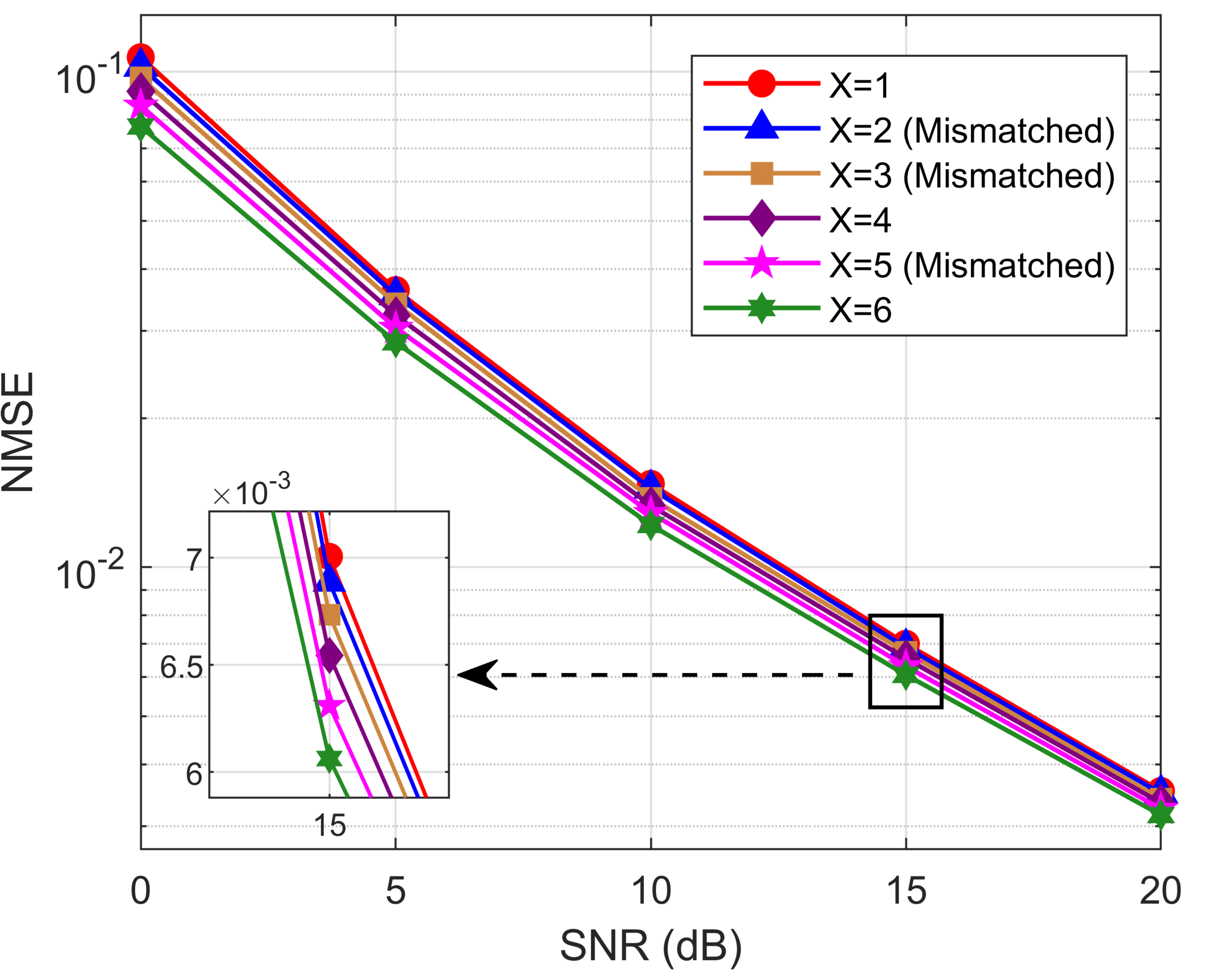}  
	\caption{NMSE performance of CM-CEFM in mismatched scenarios with different numbers of overlapped scatterers with $L=6$.}
	\label{Fig13}
\end{figure}

\begin{figure}[t]
	\centering
	\includegraphics[width=0.43\textwidth]{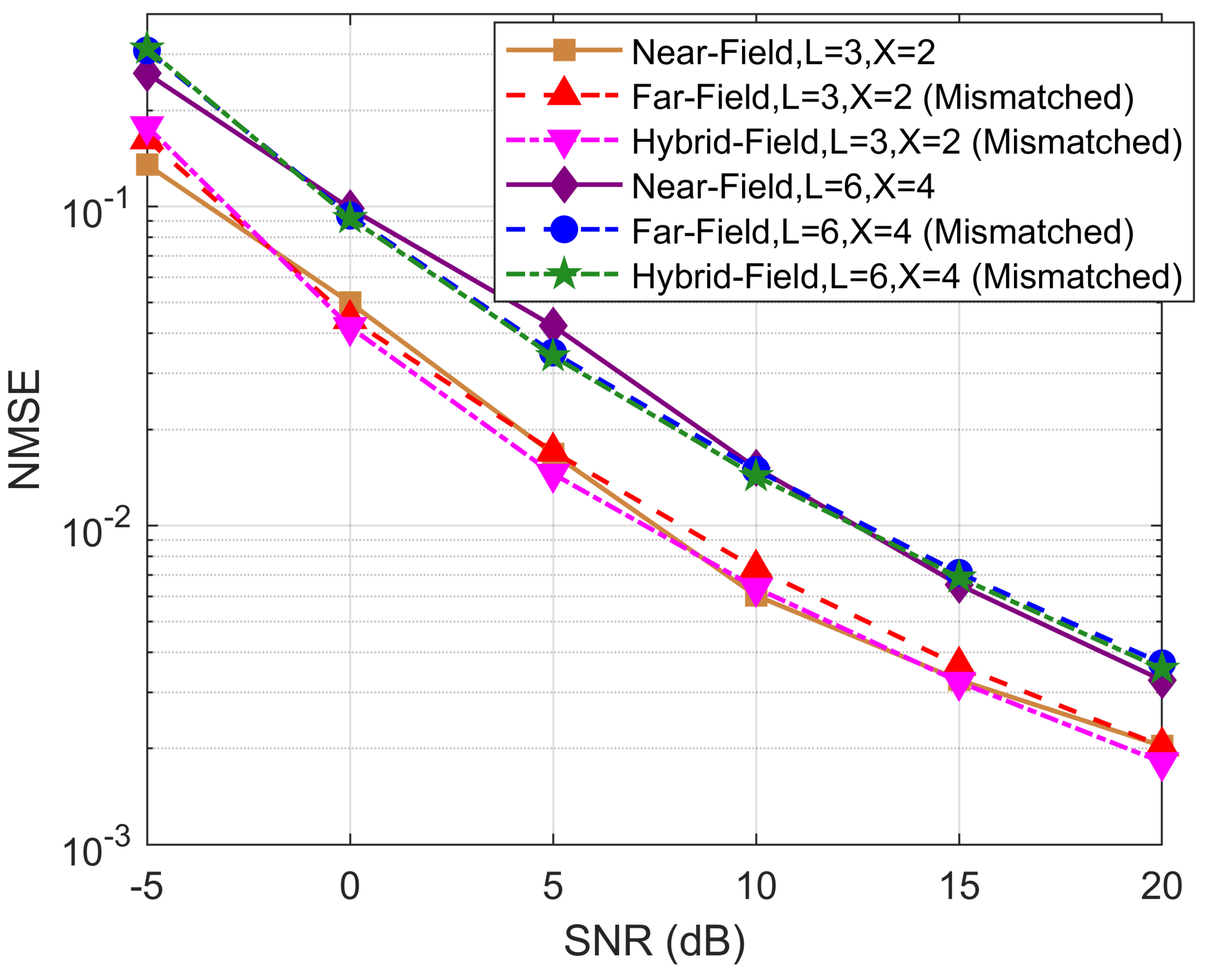}
	\caption{NMSE performance of CM-CEFM in mismatched far-field and hybrid-field scenarios with $L=3$ and $L=6$.}\label{Fig14}
\end{figure}

Fig.~\ref{Fig12} shows the NMSE performance of CM-CEFM in mismatched scenarios with different numbers of paths. All curves in this figure indicate the performance of a unified model trained with the dataset including $L=3$ and $6$ and tested in scenarios with different values of $L$. That is, scenarios with $L=1,2,4,5$ are not seen by CM-CEFM in the training stage. Even so, CM-CEFM still delivers the decent performance in these mismatched scenarios. The performance variation versus $L$ exhibit the reasonable trend and coincides with the fact that more channel paths make channel estimation more difficult.
Fig.~\ref{Fig13} shows the NMSE performance of CM-CEFM in mismatched scenarios with different numbers of overlapped scatterers with $L=6$. Scenarios with $X=2,3,5$ are not seen by CM-CEFM in the training stage. The NMSE decreases as $X$ increases and the trend is not violated even if CM-CEFM encounters mismatched scenarios.
Fig.~\ref{Fig14} shows the NMSE performance of CM-CEFM in mismatched far-field and hybrid-field scenarios with $L=3$ and $L=6$. In the hybrid-field case with $L=3$ and $X=2$, there are two near-field paths with one overlapped scatterer and one far-field path with one overlapped scatterer. In the hybrid-field case with $L=6$ and $X=4$, both paths and overlapped scatterers are equally divided into the near field and far field. From this figure, the performance of CM-CEFM is hardly degraded in mismatched scenarios. Figs.~\ref{Fig12}--\ref{Fig14} demonstrate the robustness of CM-CEFM to different numbers of channel paths and overlapped scatterers as well as different propagation effects.

\begin{figure}[t]
	\centering
	\includegraphics[width=0.47\textwidth]{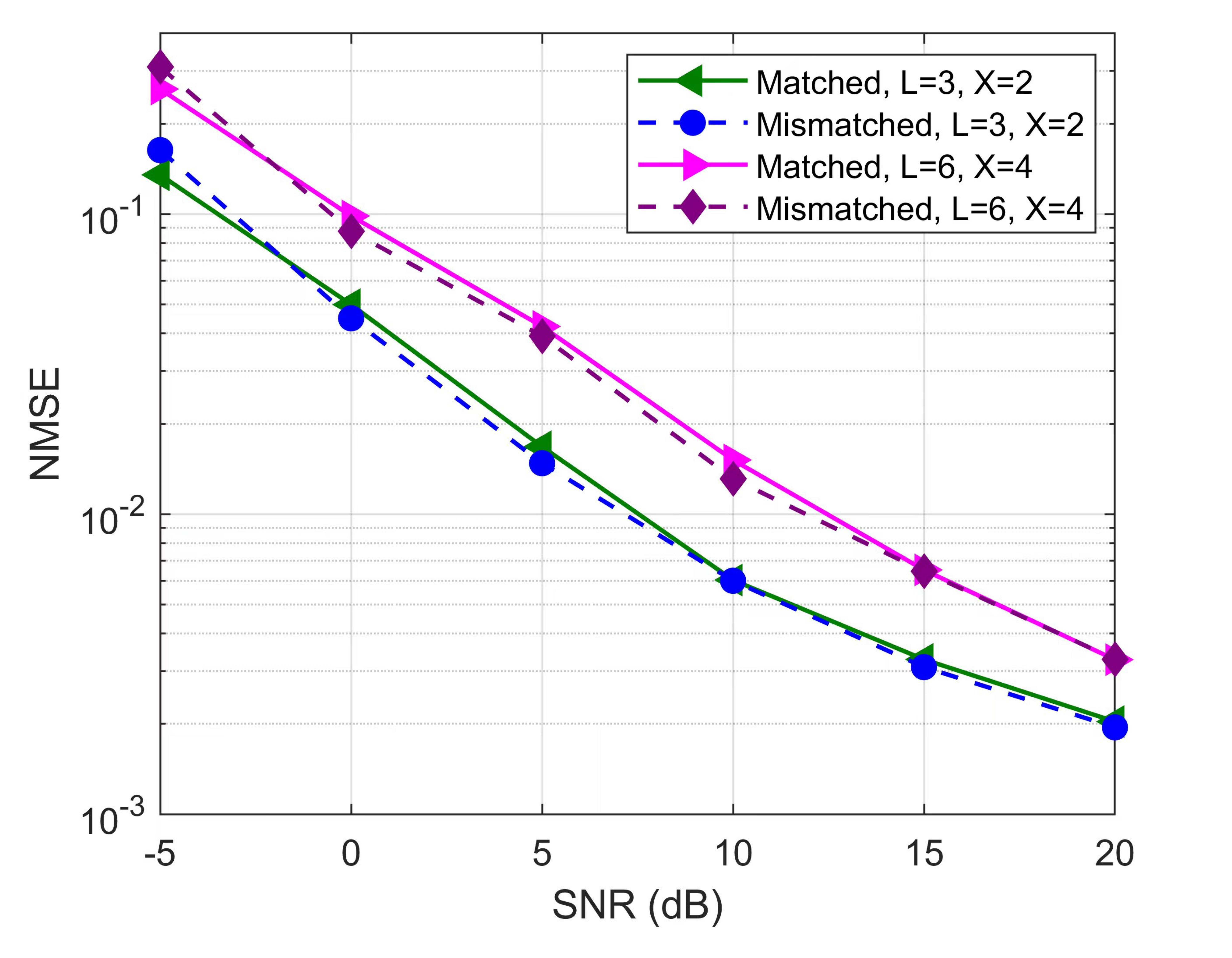}
	\caption{NMSE performance of CM-CEFM under the mismatched distribution of the reflection coefficient.}\label{Fig15}
\end{figure}

Fig.~\ref{Fig15} shows the NMSE performance of CM-CEFM under the mismatched distribution of the reflection coefficient $s_k$ for $k=1,\ldots,K$ with $L=3, X=2$ and $L=6, X=4$. The matched case means that $s_k$ is CSCG distributed in both the training set and testing set. In the mismatched case, $s_k$ is CSCG distributed in the training set while Rician distributed in the testing set. From this figure, the mismatched distribution of the reflection coefficient hardly degrades the performance and even improves the accuracy in most SNR values.

\begin{figure}[t]
	\centering
	\includegraphics[width=0.43\textwidth]{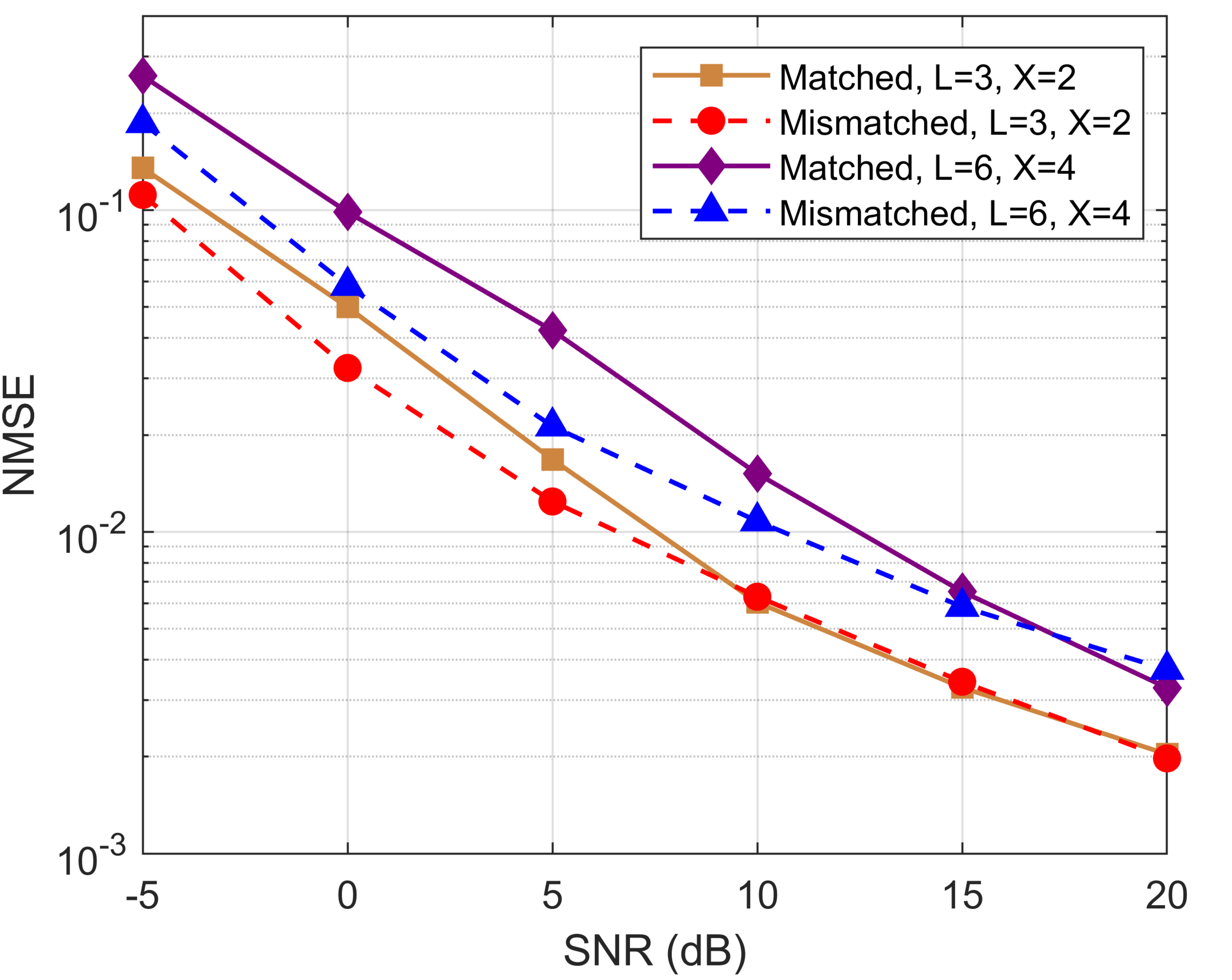}
	\caption{NMSE performance of CM-CEFM under the mismatched dataset.}\label{Fig16}
\end{figure}

Fig.~\ref{Fig16} shows the NMSE performance of CM-CEFM under the mismatched dataset with $L=3, X=2$ and $L=6, X=4$. The matched case means that the training set and testing set are generated under the same framework of data generation as per Section VI.A. In the mismatched case, the training set is generated under the framework of data generation as per Section VI.A while the testing set is generated as per DeepMIMO dataset with the near-field scenario \cite{deepmimo}. From this figure, CM-CEFM performs even better on the mismatched DeepMIMO dataset, especially at the low and middle SNR regions, demonstrating the superior generalization capability of CM-CEFM in terms of different channel characteristics.

\section{Conclusion}

In this article, CM-CEFM is proposed to realize the sensing-enhanced channel estimation by addressing the problem of fusing the heterogeneous communication pilot modality and radar echo modality. CM-CEFM is composed of the multimodal preprocessing module, multimodal embedding module, LLM module, and postprocessing module. Via elaborating the other three modules, the LLM module can be effectively incorporated into the backbone of CM-CEFM to play the role of deeply grasping the heterogeneous features. A training strategy for CM-CEFM using the synthetic dataset is also developed to deliver a unified model applicable to different scenarios. Then the explainability of CM-CEFM is investigated to disclose the enhancement mechanism of sensing-aided channel estimation and to guarantee the sustainable design with the theoretical guidance. To demonstrate whether the radar sensing information impacts the theoretical bound as well as to provide a reference bound to evaluate the performance of CM-CEFM, CRLB of the sensing-aided channel estimation is derived. Finally, extensive simulation results are presented to validate the effectiveness of the proposed CM-CEFM as well as to visualize the explainability of CM-CEFM with extracting useful insights.

\end{document}